\documentclass[letterpaper, 10 pt, conference]{ieeeconf}
\IEEEoverridecommandlockouts
\usepackage[T1]{fontenc}
\usepackage[utf8]{inputenc}
\usepackage{cite}
\usepackage{xcolor}
\usepackage{amsmath,amssymb,amsfonts,amsthm}
\usepackage{graphicx}
\usepackage{tikz}
 \usetikzlibrary{positioning,fit,backgrounds,calc}
\usetikzlibrary{arrows.meta,patterns}
\definecolor{colp1}{HTML}{1F77B4}   
\definecolor{colp2}{HTML}{2CA02C}   
\definecolor{colp3}{HTML}{E377C2}   
\definecolor{colp4}{HTML}{C8962A}   
\definecolor{colact}{HTML}{D62728}  
\usepackage[font=scriptsize]{caption}
\usepackage{subcaption}
\let\labelindent\relax
\usepackage{enumitem}
\usepackage{float}
\usepackage{url}
\definecolor{snapPone}{HTML}{0072BD}    
\definecolor{snapPtwo}{HTML}{1A7F1A}    
\definecolor{snapPthree}{HTML}{E000E0}  
\definecolor{snapPfour}{HTML}{B8860B}   
\definecolor{snapE}{HTML}{000000}       
\definecolor{snapSide}{HTML}{F9D6D6}    
\definecolor{snapObs}{HTML}{666666}     
\definecolor{snapObsThree}{HTML}{8C8C8C}
\DeclareRobustCommand{\snapP}[1]{\tikz[baseline=-0.55ex]\fill[#1,draw=white,line width=0.3pt] (0,0) circle (2.3pt);}
\DeclareRobustCommand{\snapE}{\tikz[baseline=-0.55ex]\fill[snapE,draw=white,line width=0.3pt] (90:2.9pt) -- (210:2.9pt) -- (330:2.9pt) -- cycle;}
\DeclareRobustCommand{\snapObs}{\tikz[baseline=-0.55ex]\fill[snapObs] (0,0) circle (3.4pt);}
\DeclareRobustCommand{\snapObsThree}{\tikz[baseline=-0.55ex]\fill[snapObsThree] (0,0) circle (3.4pt);}
\DeclareRobustCommand{\snapSide}{\tikz[baseline=-0.55ex]\draw[snapSide,line width=4pt,line cap=round] (0,0) -- (0.45,0);}
\DeclareRobustCommand{\snapFace}{\tikz[baseline=-0.55ex]\fill[snapSide] (0,-0.08) rectangle (0.55,0.1);}

\DeclareRobustCommand{\snaplegend}{{\footnotesize
  \snapP{snapPone}\,$p_1$\quad\snapP{snapPtwo}\,$p_2$\quad\snapP{snapPthree}\,$p_3$\quad
  \snapE\,$e$\quad\snapObs\,Obstacle\quad\snapSide\,Near-active edge}}

\definecolor{uniObs}{HTML}{666666}      
\DeclareRobustCommand{\uniLA}{\tikz[baseline=-0.55ex]\draw[black!75,line width=0.9pt] (-2.2pt,-2.2pt) -- (2.2pt,2.2pt) (-2.2pt,2.2pt) -- (2.2pt,-2.2pt);}
\DeclareRobustCommand{\uniObs}{\tikz[baseline=-0.55ex]\fill[uniObs] (0,0) circle (3.4pt);}
\DeclareRobustCommand{\unisnaplegend}{{\footnotesize
  \snapP{snapPone}\,$p_1$\quad\snapP{snapPtwo}\,$p_2$\quad\snapP{snapPthree}\,$p_3$\quad
  \uniLA\,$\tilde{p}_i$\quad\snapE\,$e$\quad\uniObs\,Obstacle\quad\snapSide\,Near-active edge}}

\DeclareRobustCommand{\snaplegendpursuers}{%
  \snapP{snapPone}\,$p_1$\quad\snapP{snapPthree}\,$p_2$\quad\snapP{snapPtwo}\,$p_3$\quad
  \snapP{snapPfour}\,$p_4$\quad\snapE\,$e$}
\DeclareRobustCommand{\snaplegendKfour}{{\footnotesize
  \snaplegendpursuers\quad\snapObsThree\,Obstacle\quad\snapFace\,Near-active face}}

\definecolor{distCBF}{HTML}{0072B2}     
\definecolor{distLCSS}{HTML}{E03C31}    
\definecolor{distRC}{HTML}{4C4C4C}      
\DeclareRobustCommand{\distCBF}{\tikz[baseline=-0.55ex]\draw[distCBF,line width=1.2pt] (0,0) -- (0.5,0);}
\DeclareRobustCommand{\distLCSS}{\tikz[baseline=-0.55ex]\draw[distLCSS,line width=1.2pt,dash pattern=on 4.8pt off 1.92pt] (0,0) -- (0.5,0);}

\definecolor{cdObs}{HTML}{BDBDBD}       
\definecolor{cdEnc}{HTML}{B8860B}       
\DeclareRobustCommand{\cdObs}{\tikz[baseline=-0.55ex]\fill[cdObs] (0,-0.08) rectangle (0.45,0.1);}
\DeclareRobustCommand{\cdEnc}{\tikz[baseline=-0.55ex]\fill[pattern=north east lines,pattern color=cdEnc] (0,-0.08) rectangle (0.45,0.1);}
\DeclareRobustCommand{\cendistlegend}{{\scriptsize
  \distCBF\,$\mathcal G=\mathcal K_4$\quad
  \distLCSS\,$\mathcal G=\mathcal C_4$\quad
  \cdObs\,Obstacle constraints active\quad
  \cdEnc\,Encirclement constraints active}}   
\newcommand{\snap}[2]{%
  \begin{minipage}[t]{0.24\linewidth}\centering
  \includegraphics[width=\linewidth]{#1}\\[-1pt]
  {\scriptsize $t=#2$\,s}\end{minipage}}

\newtheorem{remark}{Remark}
\newtheorem{theorem}{Theorem}
\newtheorem{lemma}{Lemma}
\newtheorem{proposition}{Proposition}
\newtheorem{definition}{Definition}
\newtheorem{problem}{Problem}
\newtheorem{assumption}{Assumption}

\allowdisplaybreaks

\title{\LARGE \bf
Distributed Pursuit for Encirclement and Capture \\ via Robust Control Barrier Functions
}

\author{Dinesh Patra, Deepak~G
        and~Ashish~R.~Hota%
\thanks{D. Patra and A. R. Hota are with the Department of Electrical Engineering, Indian Institute of Technology (IIT) Kharagpur, India. Deepak G is with the Department of Aerospace Engineering, IIT Kharagpur, India. Email: dinesh.patra912@kgpian.iitkgp.ac.in, deepak212@kgpian.iitkgp.ac.in, ahota@ee.iitkgp.ac.in.}}

\begin{document}

\maketitle
\thispagestyle{empty}
\pagestyle{empty}

\begin{abstract}
We consider a pursuit-evasion scenario in which a team of pursuers must
capture an evader with an unknown strategy while keeping it inside the
convex hull of their positions and avoiding collisions with one another
and with static obstacles. Existing encirclement strategies rely on
kinematic or linear models, are mostly limited to the plane, and do not
account for collision and obstacle avoidance. In this paper,
we show that signed areas in two dimensions and signed volumes in three
dimensions are necessary and sufficient certificates of encirclement and
encode them as robust CBF constraints for pursuers with general
control-affine dynamics. These constraints are affine in the pursuers'
inputs and account for the worst-case evader input. Furthermore, we enforce these constraints, together with input, collision, and obstacle avoidance constraints, through a distributed safety filter that minimally modifies a nominal controller that is designed to provide capture guarantees. Numerical case studies with a single-integrator evader and either single-integrator pursuers in two and three dimensions or planar unicycle pursuers illustrate the effectiveness of the proposed framework. A software-in-the-loop case study with quadrotors in Gazebo further validates the controller in a high-fidelity simulation.\footnote{Videos of all case studies, including the software-in-the-loop simulations, are available at \url{https://distributed-pursuit-rcbf.github.io/}.}
\end{abstract}

\section{Introduction}
Consider a team of interceptor drones responding to an unauthorized vehicle near a critical facility, such as an
airport or a power plant. Rather than simply chasing the intruder, the interceptors must keep it confined within their formation while closing in to neutralize it. The interceptors must achieve this safely, without knowing the intruder's evasion strategy and relying only on local communication with their teammates. This scenario motivates a multi-pursuer single-evader problem in which the pursuers must (i) confine the evader inside the convex hull of their positions at all times, (ii) avoid collisions with one another and with obstacles, (iii) operate in a distributed manner, with each pursuer relying only on its own measurement of the evader's state and information shared by its neighbors, and (iv) eventually, capture the intruder.

Pursuit-evasion games have been studied extensively since the seminal
work of Isaacs \cite{isaacs_book}; see \cite{ref_accsurvey_weintraub2020introduction} for a recent overview.
Among their different variants, encirclement-guaranteed pursuit has
emerged as a key research direction.
Early studies on encirclement \cite{ref_early_encircle_lion_jankovic1978man,
ref_early_kopparty2005framework,ref_early_encircle_marasco2012model,
ref_early_bopardikar2014k} were motivated by surveillance and defense scenarios,
where restricting the opponent's motion and approaching it progressively
is preferable to immediate capture. 
Subsequent works have studied encirclement under different assumptions
on the players' speeds, information, and objectives, treating it either
as essential for capture \cite{ref_encirclement_faster_chen2016multi,
ref_encirclement_faster_garcia2021cooperative} or as an objective separate
from capture \cite{ref_slow_RMPC_encirclement_wang2025distributed, ref_RMPC_patra20253d}.

Several works address capture \cite{ref_Vornoi_area_zhou2016cooperative,ref_ratnoo_kumar2025cooperative} and encirclement-guaranteed
capture \cite{ref_slow_RMPC_encirclement_wang2025distributed,ref_RMPC_patra20253d,
ref_slow_encirclement_wang2023distributed,ref_patra2026encirclement}
without knowledge of the evader's strategy. 
Voronoi-based strategies \cite{ref_Vornoi_area_zhou2016cooperative,
ref_ratnoo_kumar2025cooperative,ref_slow_encirclement_wang2023distributed}
exploit the geometry of the evader's Voronoi cell. However,
\cite{ref_ratnoo_kumar2025cooperative} requires a centralized server
with access to the evader's velocity, and the encirclement analysis
in \cite{ref_slow_encirclement_wang2023distributed} assumes that the
evader converges to the centroid of its Voronoi cell. 
The partition-based robust MPC approach for planar
pursuit in \cite{ref_slow_RMPC_encirclement_wang2025distributed} assigns each pursuer an encirclement-guaranteed sector in the evader-centered frame, and each
pursuer then solves a decentralized robust MPC problem treating the
evader's input as a bounded disturbance. Our prior work \cite{ref_RMPC_patra20253d} extends this approach to three dimensions, where at least eight pursuers are required. These formulations, however, rely on linear models, exclude collision and obstacle constraints, and apply only to initial configurations inside the convex hull that admit an encirclement-guaranteed partition. 

Among these works, our prior work \cite{ref_patra2026encirclement}
guarantees both encirclement and finite-time capture for planar pursuit,
using signed-area certificates and closed-form decentralized strategies
with an explicit capture-time bound. These strategies, however, are
restricted to kinematic point models, ignore collisions, and switch when the evader reaches an edge of the convex hull. Furthermore, their extension to three-dimensional space is not straightforward as the geometry of the convex
hull becomes considerably more complex. 

Control barrier functions (CBFs) \cite{ref_CBF_ames2017control,
ref_CBF_cohen_cohen2023adaptive} have recently been adopted in pursuit-evasion \cite{ref_CBF_pursuit_ACC21_reach_avoid, ref_faster_CBF_TAES25_chen2025cooperative,
ref_3D_guidance_CBF_JGCD26_zhou2026three}. In this framework, a nominal controller is minimally modified by solving an optimization problem whose constraints render a safe set forward invariant. In particular, CBFs have been used to preserve Apollonius-based defense manifolds in planar reach-avoid
games \cite{ref_CBF_pursuit_ACC21_reach_avoid}, to maintain heading
coverage against a faster, time-limited intruder in three
dimensions \cite{ref_faster_CBF_TAES25_chen2025cooperative}, to sustain
coverage conditions in cooperative interception \cite{ref_3D_guidance_CBF_JGCD26_zhou2026three,
ref_AST26_3D_coverage_barrier_li2026coverage}, and to enforce collision
avoidance among interceptors \cite{ref_CBF_missile_ACC26_autenrieb2026decentralized}.
Beyond pursuit-evasion, CBFs have been used to satisfy position, attitude, and
thrust constraints of a spacecraft formation that circumnavigates and inspects
a non-adversarial target \cite{yi2026dynamic}.
In these works, however, the barrier functions do not encode
confinement of the evader within the pursuers' formation.
Furthermore, the barrier conditions either require the adversary's instantaneous velocity or acceleration \cite{ref_faster_CBF_TAES25_chen2025cooperative,
ref_3D_guidance_CBF_JGCD26_zhou2026three}, omit input
bounds \cite{ref_3D_guidance_CBF_JGCD26_zhou2026three}, or are imposed
only softly, as a reward in a learning-based guidance
law \cite{ref_AST26_3D_coverage_barrier_li2026coverage}.

In summary, while existing works address encirclement, capture, or safety under specific assumptions, we are not aware of any work that guarantees encirclement against unknown, bounded evader inputs for general control-affine pursuers while accommodating collision and obstacle avoidance in a distributed manner. In this work, we address this gap by encoding encirclement as robust CBF constraints, enforced jointly with collision and obstacle
constraints in a distributed safety filter for both two- and three-dimensional settings. Our main contributions are as follows.
\begin{enumerate}[leftmargin=*]
\item We first formalize the signed-area certificates of encirclement
used in \cite{ref_patra2026encirclement} in the two-dimensional plane
and, to the best of our knowledge for the first time, leverage signed-volume certificates in three-dimensional space, proving that both
are necessary and sufficient for encirclement.
\item We then encode these certificates as robust CBFs for pursuers
with general control-affine dynamics, which yields constraints that are
affine in the pursuers' inputs, account for the worst-case evader input
within its admissible set, and do not require geometry-specific pursuer
strategies. We further show that these constraints cannot be satisfied
at every encircled state if the evader can attain an instantaneous
velocity that some pursuer cannot.
\item Next, we leverage the distributed framework for network
optimization problems with shared constraints proposed
in \cite{mestres2024distributed} to enforce the robust encirclement
constraints jointly with input, inter-pursuer collision, and obstacle
avoidance constraints. In the resulting distributed safety filter, each
pursuer computes its own input using its measurement of the evader's state and
information exchanged with its neighbors, while minimally modifying a nominal controller that is designed to provide capture guarantees.
\end{enumerate}
Finally, we illustrate the proposed framework through numerical case
studies in two and three dimensions, using representative control-affine
agent models and evader policies. We also present a case study that
validates the controller in a high-fidelity Gazebo simulation using
ROS\,2.

\subsection{Preliminaries and Notation} \label{sec:prelim_notation}
We denote the $d$-dimensional Euclidean space by $\mathbb{R}^d$ and the set of real $m$-by-$n$ matrices by $\mathbb{R}^{m\times n}$. Given a positive integer $n$, we denote $[n]:=\{1,\dots,n\}$. Given $x \in \mathbb{R}^{n}$, $\|x\|$ denotes its Euclidean norm. For a set $\mathcal{A}$, $|\mathcal{A}|$ denotes its cardinality.
For vectors or matrices $X_1,\dots,X_m$ with the same number of columns,
$\operatorname{col}(X_1,\dots,X_m):=[X_1^\top,\dots,X_m^\top]^\top$
denotes the matrix formed by stacking them.

The convex hull of $p_1,\dots,p_n\in\mathbb{R}^d$ is denoted by $\mathcal{H}(p_1,\dots,p_n)=\mathcal{H}\big(\{p_j\}_{j\in[n]}\big):=\{p\in\mathbb{R}^d \mid p=\sum_{j\in[n]}\lambda_j p_j,\ \lambda_j\ge 0,\ \sum_{j\in[n]}\lambda_j=1\}$.

For $a,b\in\mathbb{R}^3$, $a\times b\in\mathbb{R}^3$ denotes the cross
product of vectors $a$ and $b$. For a matrix $M=[\,m_1,\dots,m_d\,]\in\mathbb{R}^{d\times d}$ with columns
$m_i\in\mathbb{R}^d$, $i\in[d]$, its determinant is denoted by
$\det(M)=\det[\,m_1,\dots,m_d\,]$. For $d=3$, the determinant and the cross
product are related through the scalar triple product as $\det[\,a,\ b,\ c\,]=a^\top(b\times c)$, where $a,b,c\in\mathbb{R}^3$. For $a_1,\dots,a_d\in\mathbb{R}$, $\operatorname{diag}(a_1,\dots,a_d)$
denotes the $d$-by-$d$ diagonal matrix with diagonal entries
$a_1,\dots,a_d$.

For $x,y,z\in\mathbb R^2$, the signed area of the triangle $xyz$ is
$A(xyz):=\tfrac12\det[\,x-z,\;y-z\,]$; it satisfies $A(xyz)>0$ if and only if
$x$, $y$ and $z$ appear in counterclockwise order.
For $p,q,r,s\in\mathbb R^3$, we define
$V(pqrs):=\tfrac16\det[\,p-s,\;q-s,\;r-s\,]$, which denotes the signed
volume of the tetrahedron $pqrs$. Furthermore, $V(pqrs)>0$ if and only if
$s$ does not lie on the plane through $p$, $q$ and $r$, and these points
appear in clockwise order when viewed from $s$. 
\section{Problem Formulation}\label{sec:problem}
We consider a pursuit-evasion problem involving $n$ pursuers and a single
evader in the unbounded workspace $\mathbb{R}^d$, $d\in\{2,3\}$, each
governed by control-affine dynamics
\begin{subequations}\label{eq:dyn}
\begin{align}
  \dot z_p^i &= f_i(z_p^i)+g_i(z_p^i)\,u_p^i, \label{eq:dyn_p}\\
  \dot z_e   &= f_e(z_e)+g_e(z_e)\,u_e,       \label{eq:dyn_e}
\end{align}
\end{subequations}
where $z_p^i \in \mathbb{R}^{n_p}$ and $u_p^i\in\mathcal{U}_i \subseteq \mathbb{R}^{n_u}$ denote the state and input of pursuer $i\in[n]$, respectively, and $z_e \in \mathbb{R}^{n_e}$ and $u_e\in\mathcal{W}\subseteq \mathbb{R}^{n_w}$ denote those of the evader, respectively.
The drift vector fields $f_i \in \mathbb{R}^{n_p}$ and $f_e \in \mathbb{R}^{n_e}$ and the control vector
fields $g_i \in \mathbb{R}^{n_p \times n_u}$ and $g_e \in \mathbb{R}^{n_e \times n_w}$ are assumed to be locally Lipschitz continuous. 
The positions\footnote{With a slight abuse of notation, we often refer to pursuers $j$ and $k$ by their positions $p_j$ and $p_k$.} of pursuer $i$ and of the evader, which form part of their respective states, are denoted by $p_i=C_i z_p^i\in\mathbb{R}^d$ and $e=C_e z_e\in\mathbb{R}^d$, where $C_i$ and $C_e$ are constant matrices that select the position components of the states. In coordinates, we write $p_i=(x_i,y_i)$ and $e=(x_e,y_e)$ for $d=2$, and $p_i=(x_i,y_i,\zeta_i)$ and $e=(x_e,y_e,\zeta_e)$ for $d=3$.

The pursuers communicate over a connected time-invariant undirected graph
$\mathcal{G}=(\mathcal{V},\mathcal{E})$, where $\mathcal{V}=[n]$ is the
set of vertices and $\mathcal{E}\subseteq\mathcal{V}\times\mathcal{V}$
is the set of edges, with $(i,j)\in\mathcal{E}$ if and only if
$(j,i)\in\mathcal{E}$. The neighbors of the pursuer $i$ are
$\mathcal{N}_i=\{j\in\mathcal{V}:(i,j)\in\mathcal{E}\}$.

We now formalize the key definitions and state the assumptions used
throughout the paper.

\begin{definition}[Encirclement]\label{def:encirclement}
The evader is said to be encircled at time $t$ if its position lies in the
convex hull of the pursuers' positions, i.e., $e(t)\in\mathcal{H}\big(\{p_j(t)\}_{j\in[n]}\big)$ \cite{ref_slow_RMPC_encirclement_wang2025distributed,ref_patra2026encirclement}.
\end{definition}

For better readability, we denote $\mathcal{H}\big(\{p_j(t)\}_{j\in[n]}\big)$
by $\mathcal{H}(t)$ or simply $\mathcal{H}$, whenever the arguments are
clear from the context.

\begin{assumption}\label{ass:initial}
The number of pursuers satisfies\footnote{At least $d+1$ pursuers are
needed to enclose a region of nonzero area ($d=2$) or nonzero volume
($d=3$); with fewer pursuers, $\mathcal{H}$ degenerates to a line segment
or a planar polygon. We consider the minimum number of pursuers $d+1$ in this work as it is the most demanding case.} $n=d+1$, where $d\in\{2,3\}$. The evader initially lies in their convex hull, i.e., $e(0)\in\mathcal H(0)$,
and $\mathcal H(0)$ is non-degenerate, i.e., the pursuers are not all collinear for $d=2$ and not all coplanar for $d=3$.
\end{assumption}

Assuming an initially encircled evader is standard in existing works that
guarantee encirclement or capture without knowledge of the evader's
strategy \cite{ref_slow_RMPC_encirclement_wang2025distributed,ref_patra2026encirclement,ref_ratnoo_kumar2025cooperative,ref_early_bopardikar2014k,ref_RMPC_patra20253d}.

\begin{definition}[Capture]\label{def:capture}
Let $\rho_{\min}(t):=\min_{i\in[n]}\|p_i(t)-e(t)\|$ with
$\rho_{\min}(0)>r_c$, where $r_c>0$ is the capture radius. The evader is
said to be captured if at least one pursuer reaches a distance $r_c$ from
it, i.e., $\rho_{\min}(t_c)=r_c$ for some $t_c>0$, where $t_c$ denotes
the first such time.
\end{definition}
A similar notion of capture is adopted
in \cite{ref_CBF_pursuit_ACC21_reach_avoid}. The pursuit terminates when
the evader is captured for the first time, e.g., when it is neutralized
upon capture.
The pursuers win if they capture the evader while keeping it encircled
until capture; otherwise, the evader wins.

In addition, we consider a cluttered environment, representative of
realistic scenarios, in which the pursuers must avoid collisions with one
another and with static obstacles. To this end, each pursuer is assigned
a collision radius $r>0$ around its position, and the workspace contains
$M$ static obstacles, each modelled as a ball with a center
$c_b\in\mathbb{R}^d$ and radius $R_b>0$, $b\in[M]$.

\begin{definition}[Inter-pursuer collision avoidance]\label{def:col}
Pursuers $i$ and $j$, $i\neq j$, are said to avoid collision at time $t$
if $\|p_i(t)-p_j(t)\|\ge D:=2r+\delta_c$, where $\delta_c>0$ is a safety
margin.
\end{definition}
\begin{definition}[Static obstacle avoidance]\label{def:obs}
Pursuer $i$ is said to avoid obstacle $b\in[M]$ at time $t$ if
$\|p_i(t)-c_b\|\ge D_b:=r+R_b+\delta_o$, where $\delta_o>0$ is a safety
margin.
\end{definition}
We next state our assumptions on the agents' inputs and on the information
available to each pursuer.

\begin{assumption}[Input sets]\label{ass:inputs}
The input sets $\mathcal{U}_i$, $i\in[n]$, of the pursuers and the input set $\mathcal{W}$ of the evader are compact and convex.
\end{assumption}

 \begin{assumption}[Information structure]\label{ass:info}
Each pursuer exchanges its state and the auxiliary variables related to the
distributed controller structure discussed in Section \ref{sec:distributed} only with its neighbors in $\mathcal{G}$, and measures the evader's
state. The evader's
input $u_e$ is unknown to the pursuers, and only its admissible set
$\mathcal{W}$ is known. 
\end{assumption}
We now formally state the problem addressed in this paper.
\begin{problem}\label{prob:main}
Consider $n$ pursuers and one evader with dynamics~\eqref{eq:dyn} that satisfy Assumptions~\ref{ass:initial}--\ref{ass:info}. Our goal is to design distributed pursuer inputs $u_p^i(t)\in\mathcal{U}_i$, $i\in[n]$, such that, for every admissible evader input $u_e(t)\in\mathcal{W}$, the evader is encircled and the pursuers avoid inter-pursuer collisions and static obstacles at all times $t\ge0$, while the inputs remain as close as possible to a nominal controller that is designed to provide capture guarantees.
\end{problem}
The key challenge is that the evader's input $u_e(t)\in\mathcal{W}$ is
unknown to the pursuers, and only its admissible set $\mathcal{W}$ is
known. To address Problem \ref{prob:main}, we first express the
encirclement, collision avoidance, and obstacle avoidance requirements as
candidate safe sets. We begin with encirclement certificates based on
signed areas and volumes for $d=2$ and $d=3$, respectively.

\begin{figure}[t]
\centering
\begin{tikzpicture}[scale=0.95, line join=round,
    pt/.style={circle, fill=black, inner sep=1.2pt},
    ev/.style={circle, fill=red!80!black, inner sep=1.5pt}]
  \coordinate (P1) at (0,0);
  \coordinate (P2) at (2.6,0.1);
  \coordinate (P3) at (1.2,2.2);
  \coordinate (E)  at (1.25,0.8);
  \fill[blue!10] (P1)--(P2)--(P3)--cycle;
  \draw[thick] (P1)--(P2)--(P3)--cycle;
  \draw[dashed] (E)--(P1) (E)--(P2) (E)--(P3);
  \node[pt,label=below left:{$p_1$}]  at (P1) {};
  \node[pt,label=below right:{$p_2$}] at (P2) {};
  \node[pt,label=above:{$p_3$}]       at (P3) {};
  \node[ev,label={[red!80!black,inner sep=1pt]below:{$e$}}] at (E) {};
  \node[font=\scriptsize] at (1.30,0.30) {$A_{12}$};
  \node[font=\scriptsize] at (1.62,1.12) {$A_{23}$};
  \node[font=\scriptsize] at (0.80,1.00) {$A_{31}$};
  \node[font=\small] at (1.3,-0.65) {(a)};
  \begin{scope}[xshift=4.3cm]
    \coordinate (Q4) at (1.0,2.4);
    \coordinate (Q1) at (2.6,1.2);
    \coordinate (Q2) at (1.9,-0.1);
    \coordinate (Q3) at (0,0.5);
    \coordinate (Ee) at (1.25,1.3);
    \fill[blue!40, fill opacity=0.15] (Q1)--(Q2)--(Q3)--cycle;
    \fill[blue!40, fill opacity=0.15] (Q4)--(Q1)--(Q2)--cycle;
    \fill[blue!40, fill opacity=0.15] (Q4)--(Q2)--(Q3)--cycle;
    \fill[blue!40, fill opacity=0.15] (Q4)--(Q3)--(Q1)--cycle;
    \draw[thick] (Q4)--(Q1) (Q4)--(Q2) (Q4)--(Q3) (Q3)--(Q2) (Q2)--(Q1);
    \draw[thick, dash pattern=on 3pt off 2pt, gray] (Q3)--(Q1);
    \draw[dashed] (Ee)--(Q4) (Ee)--(Q1) (Ee)--(Q2) (Ee)--(Q3);
    \node[pt,label=above:{$p_4$}]       at (Q4) {};
    \node[pt,label=right:{$p_1$}]       at (Q1) {};
    \node[pt,label=below:{$p_2$}]       at (Q2) {};
    \node[pt,label=left:{$p_3$}]        at (Q3) {};
    \node[ev,label={[red!80!black]above left:{$e$}}] at (Ee) {};
    \node[font=\small] at (1.3,-0.65) {(b)};
  \end{scope}
\end{tikzpicture}
\caption{Encirclement certificates. (a) $d=2$, $n=3$: joining the evader
$e$ to the pursuers splits $\mathcal{H}$ into three sub-triangles with
signed areas $A_{jk}$, $(j,k)\in\mathcal{P}$, with vertices ordered at
$t=0$ as in Section~\ref{sec:cert2d}. (b) $d=3$, $n=4$: joining $e$ to every
face splits $\mathcal{H}$ into four sub-tetrahedra with signed volumes
$V_{jkl}$, $(j,k,l)\in\mathcal{T}$, with vertices ordered at $t=0$ as in
Section~\ref{sec:cert3d}. In both cases, the evader is encircled if and
only if all signed areas (volumes) are non-negative.}
\label{fig:certificates}
\end{figure}
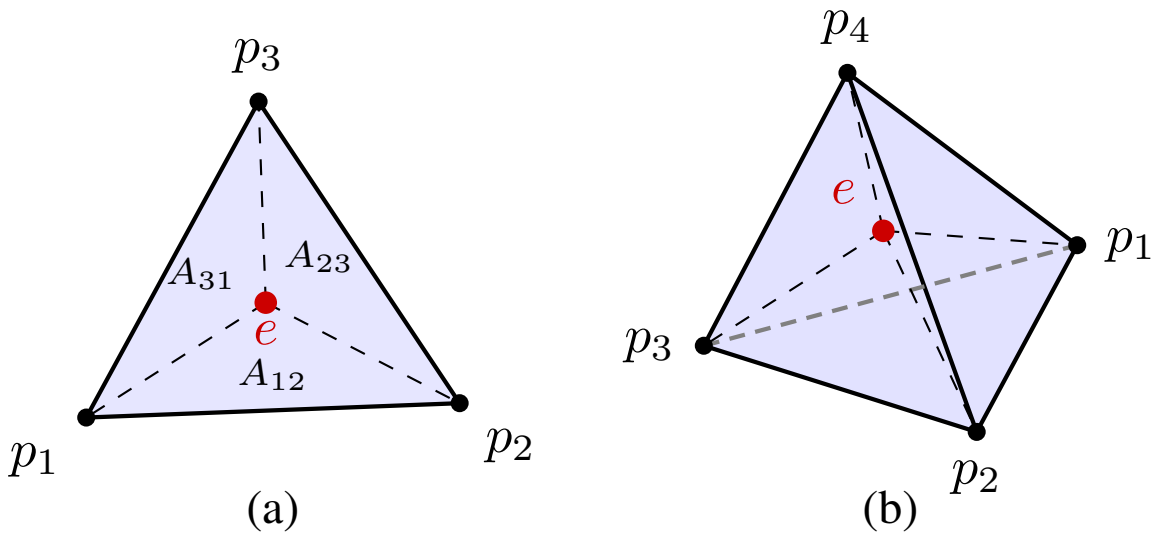
\subsection{2D Encirclement Certificates}\label{sec:cert2d}

Following Assumption \ref{ass:initial}, we consider three pursuers and a
single evader in $\mathbb{R}^2$. The convex hull $\mathcal{H}$ of the
pursuers is then a non-degenerate triangle that initially contains the
evader. Following our prior work \cite{ref_patra2026encirclement}, the
signed areas of the sub-triangles formed by joining the evader to the
pursuers serve as certificates for encirclement. An illustration for triangulation is shown in Fig.~\ref{fig:certificates}(a).

We label the pursuers as $p_1$, $p_2$ and $p_3$ in counterclockwise
order at $t=0$, and let $\mathcal P:=\{(1,2),(2,3),(3,1)\}$. The labels
and the set $\mathcal P$ are fixed for all $t\ge0$. For
$(j,k)\in\mathcal P$, joining $e$ to $p_j$ and $p_k$ yields the triangle
$p_jp_ke$, with signed area
\begin{subequations}\label{eq:area}
\begin{align}
  A_{jk} &:= A(p_jp_ke)=\tfrac12\det[\,p_j-e,\ p_k-e\,] \label{eq:area_det}\\
         &\,= \tfrac12\big[x_e(y_j-y_k)+x_j(y_k-y_e)+x_k(y_e-y_j)\big]. \label{eq:area_coord}
\end{align}
\end{subequations}
The segment joining $p_j$ and $p_k$ is referred to as the edge $p_jp_k$
of $\mathcal H$. Let $A_{\mathcal H}:=A(p_1p_2p_3)
=\sum_{(j,k)\in\mathcal P}A_{jk}$ denote the signed area of
$\mathcal H$. Since $A_{jk}$ and $A_{\mathcal H}$ depend only on the positions of the agents, they vary with time only through the motion of the agents; we write $A_{jk}(t)$ and $A_{\mathcal H}(t)$ for their values at the positions at time $t$, e.g., $A_{jk}(t)=A(p_j(t)p_k(t)e(t))$.

By the labelling and Assumption \ref{ass:initial},
$A_{\mathcal H}(0)>0$ and $A_{jk}(0)\ge0$ for all $(j,k)\in\mathcal P$.
We henceforth drop the factor $\tfrac12$
from $A_{jk}$ and $A_{\mathcal H}$, which does not affect their signs.
With the vertex ordering fixed by $\mathcal P$, the signs of the areas
$A_{jk}(t)$ certify encirclement at a given time $t$, as formalized next.

\begin{proposition}[Area certificate]\label{prop:areacert}
Suppose Assumption~\ref{ass:initial} holds. Then, at any given $t\ge0$ such that $A_{\mathcal H}(t)>0$, $e(t)\in\mathcal H(t)$ if and only if $A_{jk}(t)\ge0$ for all $(j,k)\in\mathcal P$. Furthermore, when $e(t)\in\mathcal H(t)$, exactly one area $A_{jk}(t)=0$ if and only if $e(t)$ lies on the edge $p_jp_k$ but not at its endpoints.\footnote{Such an edge is said to be
active~\cite{ref_patra2026encirclement}, and $p_j$ and $p_k$ are then
called active pursuers. The endpoints are of no concern in the pursuit
setting, since the evader is captured before it coincides with a
pursuer.}
\end{proposition}
\begin{proof}
Fix $t\ge0$ such that $A_{\mathcal H}(t)>0$. Since $\mathcal H(t)$ is then non-degenerate, $p_2(t)-p_1(t)$ and $p_3(t)-p_1(t)$ form a basis of $\mathbb R^2$.
Hence, there exist unique
$\lambda_1(t),\lambda_2(t),\lambda_3(t)\in\mathbb R$ with
$\lambda_1(t)+\lambda_2(t)+\lambda_3(t)=1$ such that
$e(t)=\lambda_1(t)p_1(t)+\lambda_2(t)p_2(t)+\lambda_3(t)p_3(t)$, known as
the barycentric coordinates of $e(t)$ with respect to
$\mathcal H(t)$~\cite[Sec.~1]{ref_rockefellar_rockafellar1970convex}. We
omit the argument $t$ henceforth. Since $\mathcal H$ is the set of convex
combinations of $p_1,p_2,p_3$~\cite[Thm.~2.3]{ref_rockefellar_rockafellar1970convex},
$e\in\mathcal H$ if and only if $\lambda_1,\lambda_2,\lambda_3\ge0$.

Next, fix $(j,k)\in\mathcal P$, and let $l\in[3]\setminus\{j,k\}$ be the
remaining index, i.e., $(j,k,l)$ is $(1,2,3)$, $(2,3,1)$ or $(3,1,2)$.
Then $e=\lambda_jp_j+\lambda_kp_k+\lambda_lp_l$ with
$\lambda_j+\lambda_k+\lambda_l=1$, and following \eqref{eq:area} we get
\begin{align}
A_{jk}
&=\det[\,p_j-e,\ p_k-e\,] \nonumber\\
&=\det[\,p_k-p_j,\ \lambda_k(p_k-p_j)+\lambda_l(p_l-p_j)\,] \nonumber\\
&=\lambda_l\det[\,p_k-p_j,\ p_l-p_j\,] \nonumber\\
&=\lambda_l\,A(p_jp_kp_l)=\lambda_l\,A_{\mathcal H}, \label{eq:bary}
\end{align}
where the intermediate equalities follow from elementary column operations
on the determinant and the last
equality holds since $(p_j,p_k,p_l)$ is a cyclic permutation of
$(p_1,p_2,p_3)$. Hence, since $A_{\mathcal H}>0$, $A_{12}$, $A_{23}$ and
$A_{31}$ have the same signs as $\lambda_3$, $\lambda_1$ and $\lambda_2$,
respectively.

\textbf{Necessity.} If $e\in\mathcal H$, then
$\lambda_1,\lambda_2,\lambda_3\ge0$, and hence, by~\eqref{eq:bary},
$A_{jk}\ge0$ for all $(j,k)\in\mathcal P$.

\textbf{Sufficiency.} If $A_{jk}\ge0$ for all $(j,k)\in\mathcal P$, then,
by~\eqref{eq:bary}, $\lambda_1,\lambda_2,\lambda_3\ge0$, and hence
$e\in\mathcal H$.

Finally, let $e\in\mathcal H$. By~\eqref{eq:bary}, $A_{jk}=0$ if and only
if $\lambda_l=0$. Hence, exactly one $A_{jk}=0$ if and only if
$\lambda_l=0$ and $\lambda_j,\lambda_k>0$, i.e., $e=\lambda_jp_j+\lambda_kp_k$
with $\lambda_j,\lambda_k>0$ and $\lambda_j+\lambda_k=1$, which means that
$e$ lies on the edge $p_jp_k$ but not at its endpoints. This completes the proof.
\end{proof}
The hypothesis $A_{\mathcal H}(t)>0$ holds at $t=0$ by
Assumption~\ref{ass:initial} and the labelling, and Lemma \ref{lem:nondeg} in
Section \ref{sec:cbf_central} shows that it is maintained for all $t\ge0$
by the proposed CBF constraints. By Proposition \ref{prop:areacert}, whenever $A_{\mathcal H}(t)>0$, encirclement at time $t$ is equivalent to $A_{jk}(t)\ge0$ for all $(j,k)\in\mathcal P$.
 To express this condition in terms of the agents' states, we note that $A_{jk}$ involves only the evader and pursuers $p_j$ and $p_k$, and collect their states in the augmented state vector $\tilde z_{jk}:=\operatorname{col}(z_p^j, z_p^k, z_e)$. Recalling that $p_j=C_jz_p^j$, $p_k=C_kz_p^k$ and $e=C_ez_e$, where $C_j$, $C_k$ and $C_e$ are constant matrices that select position components of the respective states, 
the signed area $A_{jk}$ from \eqref{eq:area} can be expressed as an explicit function of the augmented state as
\begin{equation}\label{eq:area_aug}
A_{jk}(\tilde z_{jk})=\det\big[\,C_jz_p^j-C_ez_e,\ \ C_kz_p^k-C_ez_e\,\big].
\end{equation} 
Now, following ideas from set invariance \cite{ref_CBF_cohen_cohen2023adaptive}, we define for each $(j,k)\in\mathcal{P}$ the candidate CBF $h_{jk}$ and the candidate safe set $\mathcal{C}_{jk}$ as
\begin{equation}\label{eq:h_jk}
  h_{jk}(\tilde z_{jk}):=A_{jk}(\tilde z_{jk}),\, \,
  \mathcal{C}_{jk}:=\{\tilde z_{jk}\mid h_{jk}(\tilde z_{jk})\ge 0\}.
\end{equation}
Since $h_{jk}(\tilde z_{jk}(t))=A_{jk}(\tilde z_{jk}(t))=A_{jk}(t)$, by Proposition \ref{prop:areacert}, whenever $A_{\mathcal H}(t)>0$, the evader is encircled at time $t$ if and only if $\tilde z_{jk}(t)\in\mathcal C_{jk}$ for all $(j,k)\in\mathcal P$, where each $\mathcal C_{jk}$ is a subset of the augmented state space and does not depend on $t$, noting that the evader's state is part of $\tilde z_{jk}$. Hence, keeping the evader encircled for all $t\ge0$ amounts to the forward invariance of the sets $\mathcal C_{jk}$ for all $(j,k) \in \mathcal P$ and every admissible evader input, which we enforce in Section \ref{sec:cbf_central} through robust CBF constraints.

We now turn to encirclement certificates in three-dimensional space based on signed volumes.
\subsection{3D Encirclement Certificates}\label{sec:cert3d}
Following Assumption~\ref{ass:initial}, we consider four pursuers and a
single evader in $\mathbb{R}^3$. The convex hull $\mathcal{H}$ of the
pursuers is then a non-degenerate tetrahedron that initially contains the
evader. Extending the planar construction, the signed volumes of the
sub-tetrahedra formed by joining the evader to the pursuers serve as
certificates for encirclement in 3D; refer to Fig.~\ref{fig:certificates}(b) for an illustration.

We label the pursuers as $p_1,\dots,p_4$ such that $V(p_1p_2p_3p_4)>0$ at
$t=0$, and let $\mathcal T:=\{(1,2,3),\allowbreak(1,3,4),\allowbreak
(1,4,2),\allowbreak(2,4,3)\}$.\footnote{From Section \ref{sec:prelim_notation}, $V(p_1p_2p_3p_4)>0$ implies that $p_1$, $p_2$ and $p_3$ appear
in clockwise order when viewed from $p_4$, which does not lie on the plane formed by them.} Each triplet $(j,k,l)\in\mathcal T$
corresponds to the face $\mathcal F_{jkl}$ of $\mathcal H$ with vertices
$p_j$, $p_k$ and $p_l$. The labels and the set $\mathcal T$ are fixed for
all $t\ge0$. For $(j,k,l)\in\mathcal T$, joining $e$ to $p_j$, $p_k$ and
$p_l$ yields the tetrahedron $p_jp_kp_le$, with
\begin{subequations}\label{eq:vol}
\begin{align}
  V_{jkl} &:= V(p_jp_kp_le)=\tfrac16 \det[\,p_j-e,\ p_k-e,\ p_l-e\,] \label{eq:vol_det}\\
          &\,= \tfrac16 (p_j-e)^\top\big((p_k-e)\times(p_l-e)\big). \label{eq:vol_cross}
\end{align}
\end{subequations}
Let $V_{\mathcal H}:=V(p_1p_2p_3p_4)=\sum_{(j,k,l)\in\mathcal T}V_{jkl}$ denote the signed volume of $\mathcal H$, with $V_{jkl}(t)$ and $V_{\mathcal H}(t)$ understood as in the planar case. By
the labelling and Assumption~\ref{ass:initial}, $V_{\mathcal H}(0)>0$ and
$V_{jkl}(0)\ge0$ for all $(j,k,l)\in\mathcal T$. 
We henceforth drop the factor $\tfrac16$ from $V_{jkl}$ and $V_{\mathcal H}$,
which does not affect their signs.
With the vertex ordering
fixed by $\mathcal T$, the signs of the volumes $V_{jkl}(t)$ certify
encirclement at a given time $t$, as formalized next.
\begin{proposition}[Volume certificate]\label{prop:volcert}
Suppose Assumption~\ref{ass:initial} holds. Then, at any given $t\ge0$ such that $V_{\mathcal H}(t)>0$, $e(t)\in\mathcal H(t)$ if and only if $V_{jkl}(t)\ge0$ for all
$(j,k,l)\in\mathcal T$. Furthermore, when $e(t)\in\mathcal H(t)$,
\begin{enumerate}[label=(\roman*)]
\item exactly one $V_{jkl}(t)$ is zero if and only if $e(t)$ lies on the face
  $\mathcal F_{jkl}$ but not on any of its edges, and
\item exactly two volumes are zero, namely those of the two faces sharing
  an edge $p_jp_k$, if and only if $e(t)$ lies on the edge $p_jp_k$ but
  not at its endpoints.\footnote{In case~(i), the face $\mathcal F_{jkl}$
  is said to be active, and $p_j$, $p_k$ and $p_l$ are called face-active
  pursuers. In case~(ii), the edge $p_jp_k$ is said to be active, and
  $p_j$ and $p_k$ are called edge-active pursuers.}
\end{enumerate}
\end{proposition}
\begin{proof}
Fix $t\ge0$ such that $V_{\mathcal H}(t)>0$. Since $\mathcal H(t)$ is then non-degenerate, $p_2(t)-p_1(t)$, $p_3(t)-p_1(t)$ and $p_4(t)-p_1(t)$ form a basis of $\mathbb R^3$. Hence,
there exist unique barycentric coordinates
$\lambda_1(t),\dots,\lambda_4(t)\in\mathbb R$ with
$\lambda_1(t)+\dots+\lambda_4(t)=1$ such that
$e(t)=\lambda_1(t)p_1(t)+\dots+\lambda_4(t)p_4(t)$~\cite[Sec.~1]{ref_rockefellar_rockafellar1970convex}.
We omit the argument $t$ henceforth. Since $\mathcal H$ is the set of
convex combinations of $p_1,\dots,p_4$~\cite[Thm.~2.3]{ref_rockefellar_rockafellar1970convex},
$e\in\mathcal H$ if and only if $\lambda_1,\dots,\lambda_4\ge0$.

Next, fix $(j,k,l)\in\mathcal T$, and let $m\in[4]\setminus\{j,k,l\}$ be
the remaining index, i.e., $(j,k,l,m)$ is $(1,2,3,4)$, $(1,3,4,2)$,
$(1,4,2,3)$ or $(2,4,3,1)$. Then
$e=\lambda_jp_j+\lambda_kp_k+\lambda_lp_l+\lambda_mp_m$ with
$\lambda_j+\lambda_k+\lambda_l+\lambda_m=1$, and
\begin{align}
V_{jkl}
&=\det[\,p_j-e,\ p_k-e,\ p_l-e\,] \nonumber\\
&=\lambda_m\det[\,p_j-p_m,\ p_k-p_j,\ p_l-p_j\,] \nonumber\\
&=\lambda_m\,V(p_jp_kp_lp_m)=\lambda_m\,V_{\mathcal H}, \label{eq:bary3}
\end{align}
where the intermediate equalities follow from elementary column operations
on the determinant similar to \eqref{eq:bary} and
the last equality holds since $(j,k,l,m)$ is an even permutation of
$(1,2,3,4)$. Hence, since
$V_{\mathcal H}>0$, $V_{123}$, $V_{134}$, $V_{142}$ and $V_{243}$ have the
same signs as $\lambda_4$, $\lambda_2$, $\lambda_3$ and $\lambda_1$,
respectively.

\textbf{Necessity.} If $e\in\mathcal H$, then
$\lambda_1,\dots,\lambda_4\ge0$, and hence, by~\eqref{eq:bary3},
$V_{jkl}\ge0$ for all $(j,k,l)\in\mathcal T$.

\textbf{Sufficiency.} If $V_{jkl}\ge0$ for all $(j,k,l)\in\mathcal T$,
then, by~\eqref{eq:bary3}, $\lambda_1,\dots,\lambda_4\ge0$, and hence
$e\in\mathcal H$.

Finally, let $e\in\mathcal H$. By~\eqref{eq:bary3}, the number of
vanishing volumes equals the number of vanishing barycentric coordinates,
and $V_{jkl}=0$ if and only if $\lambda_m=0$, where $p_m$ is the pursuer
opposite the face $\mathcal F_{jkl}$.
(i) Exactly one $V_{jkl}=0$ if and only if $\lambda_m=0$ and
$\lambda_j,\lambda_k,\lambda_l>0$, i.e., $e$ is a convex combination of
$p_j$, $p_k$ and $p_l$ with positive weights, which means that $e$ lies on
the face $\mathcal F_{jkl}$ but not on any of its edges.
(ii) Exactly two volumes vanish if and only if exactly two barycentric
coordinates vanish, say those of the two pursuers not on an edge
$p_jp_k$, while $\lambda_j,\lambda_k>0$, i.e., $e$ is a convex combination
of $p_j$ and $p_k$ with positive weights, which means that $e$ lies on the
edge $p_jp_k$ but not at its endpoints. The two vanishing volumes are
those of the faces opposite these two pursuers, i.e., the two faces
sharing the edge $p_jp_k$. This completes the proof.
\end{proof}

Similar to Proposition \ref{prop:areacert}, the hypothesis $V_{\mathcal H}(t)>0$ of Proposition \ref{prop:volcert} holds at $t=0$ and is maintained for all $t\ge0$ by Lemma \ref{lem:nondeg} presented in the following section.
By Proposition \ref{prop:volcert}, whenever $V_{\mathcal H}(t)>0$, encirclement at time $t$ is equivalent to $V_{jkl}(t)\ge0$ for all $(j,k,l)\in\mathcal T$.
As in the planar case, $V_{jkl}$ involves only the
evader and pursuers $p_j$, $p_k$ and $p_l$, whose states we collect in the
augmented state vector
$\tilde z_{jkl}:=\operatorname{col}(z_p^j, z_p^k, z_p^l, z_e)$. Using
$p_j=C_jz_p^j$, $p_k=C_kz_p^k$, $p_l=C_lz_p^l$ and $e=C_ez_e$, the signed
volume $V_{jkl}$ from \eqref{eq:vol} becomes an explicit function of the
augmented state,
\begin{equation}\label{eq:vol_aug}
  V_{jkl}(\tilde z_{jkl})=\det\big[\,C_jz_p^j-C_ez_e,\ C_kz_p^k-C_ez_e,\ C_lz_p^l-C_ez_e\,\big].
\end{equation}
Accordingly, we define for each $(j,k,l)\in\mathcal{T}$ the candidate CBF $h_{jkl}$ and the candidate safe set $\mathcal{C}_{jkl}$ as
\begin{equation}\label{eq:h_jkl}
  h_{jkl}(\tilde z_{jkl}):=V_{jkl}(\tilde z_{jkl}),\, \,
  \mathcal{C}_{jkl}:=\{\tilde z_{jkl}\mid h_{jkl}(\tilde z_{jkl})\ge 0\}.
\end{equation}
As in the planar case, the evader is then encircled at time $t$ if and only if $\tilde z_{jkl}(t)\in\mathcal C_{jkl}$ for all $(j,k,l)\in\mathcal T$, where each $\mathcal C_{jkl}$ is a subset of the augmented state space and does not depend on $t$. Hence, keeping the evader encircled for all $t\ge0$ amounts to the forward invariance of the sets $\mathcal C_{jkl}$ for all $(j,k,l)\in\mathcal T$ and every admissible evader input.

\subsection{Collision and Static Obstacle Avoidance}\label{sec:collision}

Besides encirclement, the pursuers must satisfy the collision and obstacle
avoidance requirements in Definitions \ref{def:col} and \ref{def:obs},
which we express next as candidate safe sets.

\textit{Inter-pursuer collision avoidance:} Following
Definition~\ref{def:col}, we define
\begin{equation}\label{eq:h_col}
  h^c_{ij}(z_p^i,z_p^j):=\|C_iz_p^i-C_jz_p^j\|^2-D^2,
\end{equation}
and the corresponding candidate safe set
\begin{equation}\label{eq:coll_safe_set}
  \mathcal{C}^c_{ij}:=\{(z_p^i,z_p^j)\mid h^c_{ij}(z_p^i,z_p^j)\ge 0\},
\end{equation}
where $i\in[n]$ and $j\in[n]\setminus\{i\}$, i.e., each pursuer avoids
collisions with all\footnote{Since $h^c_{ij}=h^c_{ji}$, the sets
$\mathcal{C}^c_{ij}$ and $\mathcal{C}^c_{ji}$ coincide, and each such set
represents a single constraint shared by pursuers $i$ and $j$.} other
pursuers.

\textit{Static obstacle avoidance:} Following Definition~\ref{def:obs},
we define
\begin{equation}\label{eq:h_obs}
  h^o_{ib}(z_p^i):=\|C_iz_p^i-c_b\|^2-D_b^2,
\end{equation}
and the corresponding candidate safe set
\begin{equation}\label{eq:obs_safe_set}
  \mathcal{C}^o_{ib}:=\{z_p^i\mid h^o_{ib}(z_p^i)\ge 0\},
\end{equation}
where $i\in[n]$ and $b\in[M]$.

In the following section, we leverage these candidate safe sets to derive CBF-based constraints on the pursuers' inputs and combine them into a single centralized optimization problem before moving to the distributed implementation.
\section{Centralized CBF-Based Safety Filter}\label{sec:cbf_central}
In this section, we first briefly review the notion of robust control barrier
functions (CBFs) \cite{ref_CBF_cohen_cohen2023adaptive,ref_robust_CBF_buch2021robust}
which we leverage to enforce the forward invariance of the candidate safe sets of
Section \ref{sec:problem} for every admissible evader input.

Consider a control-affine system
\begin{equation}\label{eq:gen_sys}
  \dot z=f(z)+g(z)\,u+d(z)\,w,
\end{equation}
where $u\in\mathcal U$ is the control input and $w\in\mathcal W$ is an unknown
input taking values in a compact set $\mathcal W$. Let $h$ be a continuously
differentiable function with superlevel set
$\mathcal C=\{z\mid h(z)\ge0\}$. Following \cite{ref_CBF_cohen_cohen2023adaptive,ref_robust_CBF_buch2021robust},
$h$ is a robust CBF on $\mathcal C$ if there exists a locally Lipschitz extended
class $\mathcal K_\infty$ function $\alpha$ and an open set
$\mathcal D\supseteq\mathcal C$ such that, for all $z\in\mathcal D$,
\begin{equation}\label{eq:cbf_cond}
  \sup_{u\in\mathcal U}\,\inf_{w\in\mathcal W}
  \big[L_fh(z)+L_gh(z)\,u+L_dh(z)\,w\big]\ \ge\ -\alpha\big(h(z)\big).
\end{equation}
In that case, any locally Lipschitz controller $u=k(z)$ satisfying
\begin{equation}\label{eq:cbf_cond_k}
  L_fh(z)+L_gh(z)\,k(z)+\inf_{w\in\mathcal W}L_dh(z)\,w\ \ge\ -\alpha\big(h(z)\big)
\end{equation}
for all $z\in\mathcal D$ renders $\mathcal C$ forward invariant for the closed-loop system $\dot z=f(z)+g(z)\,k(z)+d(z)\,w$ and every admissible signal $w\in\mathcal W$, i.e., every solution with $z(0)\in\mathcal C$ satisfies $z(t)\in\mathcal C$ for all $t\ge0$.
The condition \eqref{eq:cbf_cond} constrains the input only if $L_gh(z)\neq0$, i.e., if $h$ has relative degree one with respect to $u$. If $L_gh(z)=0$ for all $z$, the input does not appear in \eqref{eq:cbf_cond}, and higher-order CBF formulations or a reformulation of $h$ are required \cite{ref_CBF_cohen_cohen2023adaptive}.

We now derive robust CBF constraints that enforce the forward invariance of each candidate safe set
of Section \ref{sec:problem} and show that the encirclement constraints preserve the non-degeneracy of $\mathcal H$. We then establish a necessary condition for their joint feasibility and
formulate the resulting centralized CBF-based optimization problem.
\subsection{2D Encirclement Constraints}\label{sec:cbf_enc} 
Recall from Section~\ref{sec:problem} that encirclement in 2D is certified by
the candidate CBFs $h_{jk}(\tilde z_{jk}):=A_{jk}(\tilde z_{jk})$,
$(j,k)\in\mathcal P$. To apply \eqref{eq:cbf_cond} to each $h_{jk}$, we compute its
time derivative along the dynamics of the agents involved. Since $h_{jk}$
depends on the agents' states only through the positions $p_j=C_jz_p^j$,
$p_k=C_kz_p^k$ and $e=C_ez_e$, we first differentiate \eqref{eq:area} with
respect to these positions, which gives
\begin{equation}\label{eq:grad_area}
\begin{aligned}
  c^j_{jk}&:=\nabla_{p_j}A_{jk}=[\,y_k-y_e,\ x_e-x_k\,]^\top,\\
  c^k_{jk}&:=\nabla_{p_k}A_{jk}=[\,y_e-y_j,\ x_j-x_e\,]^\top,\\
  c^e_{jk}&:=\nabla_{e}A_{jk}=[\,y_j-y_k,\ x_k-x_j\,]^\top.
\end{aligned}
\end{equation}
Let $v_a:=\dot p_a$ and $v_e:=\dot e$ denote the instantaneous velocities
of pursuer $a\in[n]$ and of the evader, respectively. By~\eqref{eq:dyn},
\begin{subequations}\label{eq:vel}
\begin{align}
  v_a &= C_a\dot z_p^a = C_a\big(f_a(z_p^a)+g_a(z_p^a)\,u_p^a\big), \label{eq:vel_p}\\
  v_e &= C_e\dot z_e = C_e\big(f_e(z_e)+g_e(z_e)\,u_e\big). \label{eq:vel_e}
\end{align}
\end{subequations}
Hence, by the chain rule,
\begin{equation}\label{eq:area_dot_vel}
  \dot h_{jk}=(c^j_{jk})^\top v_j+(c^k_{jk})^\top v_k+(c^e_{jk})^\top v_e.
\end{equation}
To express~\eqref{eq:area_dot_vel} in the form~\eqref{eq:cbf_cond}, in
which the inputs appear explicitly, we note that, by~\eqref{eq:dyn}, the
augmented state $\tilde z_{jk}=\operatorname{col}(z_p^j,z_p^k,z_e)$
evolves as
\begin{equation}\label{eq:aug2d}
  \dot{\tilde z}_{jk}=\tilde f_{jk}(\tilde z_{jk})
  + \!\!\sum_{a\in\{j,k\}}\!\!\tilde g_a(\tilde z_{jk})\,u_p^a
  +\tilde d_e(\tilde z_{jk})\,u_e,
\end{equation}
where
\begin{equation}\label{eq:aug2d_fields}
\begin{aligned}
  \tilde f_{jk}&:=\operatorname{col}\big(f_j(z_p^j),\,f_k(z_p^k),\,f_e(z_e)\big),\\
  \tilde g_j&:=\operatorname{col}\big(g_j(z_p^j),\,0,\,0\big),\, \,
  \tilde g_k:=\operatorname{col}\big(0,\,g_k(z_p^k),\,0\big),\\
  \tilde d_e&:=\operatorname{col}\big(0,\,0,\,g_e(z_e)\big),
\end{aligned}
\end{equation}
with $0$ denoting a zero matrix of compatible dimensions. Since $p_j$
depends only on $z_p^j$ through the linear map $p_j=C_jz_p^j$, the chain
rule gives $\nabla_{z_p^j}h_{jk}=C_j^\top c^j_{jk}$, and similarly
$\nabla_{z_p^k}h_{jk}=C_k^\top c^k_{jk}$ and
$\nabla_{z_e}h_{jk}=C_e^\top c^e_{jk}$, so that
\begin{equation}\label{eq:grad_area_aug}
  \nabla_{\tilde z_{jk}}h_{jk}
  =\operatorname{col}\big(C_j^\top c^j_{jk},\ C_k^\top c^k_{jk},\ C_e^\top c^e_{jk}\big).
\end{equation}
Consequently, substituting \eqref{eq:vel} into \eqref{eq:area_dot_vel},
the time derivative of $h_{jk}$ along \eqref{eq:aug2d},
$\dot h_{jk}=(\nabla_{\tilde z_{jk}}h_{jk})^\top\dot{\tilde z}_{jk}$, reads
\begin{equation}\label{eq:area_dot}
  \dot h_{jk}=L_{\tilde f_{jk}}h_{jk}
  +\!\!\sum_{a\in\{j,k\}}\!\!L_{\tilde g_a}h_{jk}\,u_p^a
  +L_{\tilde d_e}h_{jk}\,u_e,
\end{equation}
where $L_\phi h_{jk}:=(\nabla_{\tilde z_{jk}}h_{jk})^\top \phi$ denotes the Lie
derivative of $h_{jk}$ along $\phi$.
As only one block of each of
$\tilde g_j$, $\tilde g_k$ and $\tilde d_e$ is nonzero,
\eqref{eq:aug2d_fields} and \eqref{eq:grad_area_aug} yield
\begin{equation}\label{eq:lie_area}
\begin{aligned}
  L_{\tilde f_{jk}}h_{jk}&=\!\!\sum_{a\in\{j,k\}}\!\!(c^a_{jk})^\top C_af_a
  +(c^e_{jk})^\top C_ef_e,\\
  L_{\tilde g_a}h_{jk}&=(c^a_{jk})^\top C_ag_a,\,\,
  L_{\tilde d_e}h_{jk}=(c^e_{jk})^\top C_eg_e,
\end{aligned}
\end{equation}
with the arguments of $f_a$, $g_a$, $f_e$ and $g_e$ omitted for brevity.

Since the evader's input is unknown to the pursuers, we evaluate the infimum over $u_e\in\mathcal W$ in \eqref{eq:cbf_cond} and obtain
\begin{equation}\label{eq:cbf2d}
  L_{\tilde f_{jk}}h_{jk}+\!\!\sum_{a\in\{j,k\}}\!\!L_{\tilde g_a}h_{jk}\,u_p^a
  +\eta_{jk}\ge-\alpha_{jk}(h_{jk}),
\end{equation}
for all $(j,k)\in\mathcal P$, where $\alpha_{jk}$ is a locally Lipschitz extended class $\mathcal K_\infty$ function, and
$$\eta_{jk}(\tilde z_{jk}):=\min_{u_e\in\mathcal W}L_{\tilde d_e}h_{jk}(\tilde z_{jk})\,u_e$$ denotes the worst-case contribution of the evader. Note that $\eta_{jk}$ depends on the state and hence varies with time, and the minimum is
attained since $\mathcal W$ is compact by Assumption \ref{ass:inputs} \cite[Thm. 4.16]{ref_rudin_rudin1976principles}.
The condition \eqref{eq:cbf2d} is independent of $u_e$ and affine in the
pursuers' inputs $u_p^j$ and $u_p^k$.

\begin{remark}[Relative degree]\label{rem:reldeg2d}
If $L_{\tilde g_j}h_{jk}=L_{\tilde g_k}h_{jk}=0$ at some state, then the
pursuers' inputs do not appear in $\dot h_{jk}$ there and cannot influence the
rate of change of $A_{jk}$, while the evader may still decrease it. If this
holds for all $\tilde z_{jk}$, then $h_{jk}$ has a relative degree greater than
one, so either a reformulation or a higher-order CBF is required \cite{ref_CBF_cohen_cohen2023adaptive}.
\end{remark}

We now focus on CBF constraints for encirclement in 3D.

\subsection{3D Encirclement Constraints}\label{sec:cbf_enc3d}
Recall from Section \ref{sec:problem} that encirclement in 3D is certified by
the candidate CBFs $h_{jkl}(\tilde z_{jkl}):=V_{jkl}(\tilde z_{jkl})$,
$(j,k,l)\in\mathcal T$. As in the planar case, $h_{jkl}$ depends on the agents'
states only through the positions $p_j$, $p_k$, $p_l$ and $e$, and
differentiating \eqref{eq:vol} with respect to these positions gives
\begin{equation}\label{eq:grad_vol}
\begin{aligned}
  c^j_{jkl}&:=\nabla_{p_j}V_{jkl}=(p_k-e)\times(p_l-e),\\
  c^k_{jkl}&:=\nabla_{p_k}V_{jkl}=(p_l-e)\times(p_j-e),\\
  c^l_{jkl}&:=\nabla_{p_l}V_{jkl}=(p_j-e)\times(p_k-e),\\
  c^e_{jkl}&:=\nabla_{e}V_{jkl}=-(p_k-p_j)\times(p_l-p_j).
\end{aligned}
\end{equation}
With the velocities $v_a$, $a\in\{j,k,l\}$, and $v_e$ in
\eqref{eq:vel}, the chain rule gives
\begin{equation}\label{eq:vol_dot_vel}
\begin{aligned}
  \dot h_{jkl}&=(c^j_{jkl})^\top v_j+(c^k_{jkl})^\top v_k+(c^l_{jkl})^\top v_l+(c^e_{jkl})^\top v_e.
\end{aligned}
\end{equation}
As in the planar case, to express \eqref{eq:vol_dot_vel} in the form of
\eqref{eq:cbf_cond}, we use the augmented state
$\tilde z_{jkl}=\operatorname{col}(z_p^j,z_p^k,z_p^l,z_e)$, which evolves as
\begin{equation}\label{eq:aug3d}
  \dot{\tilde z}_{jkl}=\tilde f_{jkl}(\tilde z_{jkl})
  +\!\!\sum_{a\in\{j,k,l\}}\!\!\tilde g_a(\tilde z_{jkl})\,u_p^a
  +\tilde d_e(\tilde z_{jkl})\,u_e,
\end{equation}
where
\begin{equation}\label{eq:aug3d_fields}
\begin{aligned}
  \tilde f_{jkl}&:=\operatorname{col}\big(f_j(z_p^j),\,f_k(z_p^k),\,f_l(z_p^l),\,f_e(z_e)\big),\\
  \tilde g_j&:=\operatorname{col}\big(g_j(z_p^j),\,0,\,0,\,0\big),\, \,
  \tilde g_k:=\operatorname{col}\big(0,\,g_k(z_p^k),\,0,\,0\big),\\
  \tilde g_l&:=\operatorname{col}\big(0,\,0,\,g_l(z_p^l),\,0\big),\, \,
  \tilde d_e:=\operatorname{col}\big(0,\,0,\,0,\,g_e(z_e)\big),
\end{aligned}
\end{equation}
with $0$ denoting a zero matrix of compatible dimensions.
By the chain rule,
$\nabla_{\tilde z_{jkl}}h_{jkl}=\operatorname{col}\big(C_j^\top c^j_{jkl},\
C_k^\top c^k_{jkl},\ C_l^\top c^l_{jkl},\ C_e^\top c^e_{jkl}\big)$, and
hence, substituting \eqref{eq:vel} into \eqref{eq:vol_dot_vel}, the time derivative of $h_{jkl}$ along \eqref{eq:aug3d} reads
\begin{equation}\label{eq:vol_dot}
  \dot h_{jkl}=L_{\tilde f_{jkl}}h_{jkl}
  +\!\!\sum_{a\in\{j,k,l\}}\!\!L_{\tilde g_a}h_{jkl}\,u_p^a
  +L_{\tilde d_e}h_{jkl}\,u_e,
\end{equation}
where
\begin{equation}\label{eq:lie_vol}
\begin{aligned}
  L_{\tilde f_{jkl}}h_{jkl}&=\!\!\sum_{a\in\{j,k,l\}}\!\!(c^a_{jkl})^\top C_af_a
  +(c^e_{jkl})^\top C_ef_e,\\
  L_{\tilde g_a}h_{jkl}&=(c^a_{jkl})^\top C_ag_a,\, \,
  L_{\tilde d_e}h_{jkl}=(c^e_{jkl})^\top C_eg_e.
\end{aligned}
\end{equation}
Evaluating the infimum over $u_e\in\mathcal W$ in \eqref{eq:cbf_cond} as in
the planar case yields
\begin{equation}\label{eq:cbf3d}
  L_{\tilde f_{jkl}}h_{jkl}+\!\!\sum_{a\in\{j,k,l\}}\!\!L_{\tilde g_a}h_{jkl}\,u_p^a
  +\eta_{jkl}\ge-\alpha_{jkl}(h_{jkl}),
\end{equation}
for all $(j,k,l)\in\mathcal T$, where $\eta_{jkl}(\tilde z_{jkl})$ and
$\alpha_{jkl}$ are defined analogously to $\eta_{jk}$ and $\alpha_{jk}$
in~\eqref{eq:cbf2d}. As in the planar case, \eqref{eq:cbf3d} is independent of $u_e$
and affine in $u_p^j$, $u_p^k$ and $u_p^l$.

Next, we express the encirclement constraints in a unified form and study their properties.
\subsection{Properties of the Encirclement Constraint} 
For ease of presentation, we now express the encirclement constraints in 2D from \eqref{eq:cbf2d} and 3D from \eqref{eq:cbf3d} in a unified form. 
Both constraints have the same structure and differ only
in the pursuers involved, namely, a pair $(j,k)$ in 2D and a triple
$(j,k,l)$ in 3D. Accordingly, let $\mathcal Q:=\mathcal P$ if $d=2$ and $\mathcal Q:=\mathcal T$ if $d=3$, so that each $\kappa\in\mathcal Q$ labels one encirclement constraint, and let
$\mathcal{I}_\kappa$ denote the set of pursuers involved in it, i.e.,
$\mathcal{I}_\kappa=\{j,k\}$ for $\kappa=(j,k)$ and
$\mathcal{I}_\kappa=\{j,k,l\}$ for $\kappa=(j,k,l)$.
Using the subscript $\kappa$ in place of $jk$ or $jkl$ for all quantities
in~\eqref{eq:cbf2d} and~\eqref{eq:cbf3d}, the unified encirclement
constraint reads
\begin{equation}\label{eq:cbf_enc}
  L_{\tilde f_\kappa}h_\kappa+\!\!\sum_{a\in\mathcal{I}_\kappa}\!\!
  L_{\tilde g_a}h_\kappa\,u_p^a+\eta_\kappa\ge-\alpha_\kappa(h_\kappa),
\end{equation}
for all $\kappa\in\mathcal{Q}$, where
$\eta_\kappa(\tilde z_\kappa):=\min_{u_e\in\mathcal W}L_{\tilde d_e}h_\kappa(\tilde z_\kappa)\,u_e$,
which is attained as discussed after~\eqref{eq:cbf2d}, and $\alpha_\kappa$
is a locally Lipschitz extended class $\mathcal K_\infty$ function. Similarly, let $h_{\mathcal H}:=A_{\mathcal H}$ if $d=2$ and $h_{\mathcal H}:=V_{\mathcal H}$ if $d=3$, so that, by Sections \ref{sec:cert2d} and \ref{sec:cert3d}, $\sum_{\kappa\in\mathcal Q}h_\kappa=h_{\mathcal H}$.

Recall that Propositions \ref{prop:areacert} and \ref{prop:volcert} apply at any given $t\ge0$ such that
$h_{\mathcal H}(t)>0$. We now show that
the CBF constraints~\eqref{eq:cbf_enc} maintain this property for all $t\ge0$.
\begin{lemma}[Non-degeneracy]\label{lem:nondeg}
Let $d\in\{2,3\}$, and suppose Assumption~\ref{ass:initial} holds. If a
locally Lipschitz controller satisfies~\eqref{eq:cbf_enc} for all
$\kappa\in\mathcal Q$ and $t\ge0$, then, for every admissible evader
input, $h_{\mathcal H}(t)>0$, i.e., $\mathcal H(t)$ is non-degenerate for all $t\ge0$.
\end{lemma}
\begin{proof}
The idea is that the certificates add up to $h_{\mathcal H}$, and the CBF constraints prevent this sum from reaching zero.

Following the discussion in Sections \ref{sec:cert2d} and \ref{sec:cert3d}, $h_{\mathcal H}(0)>0$ and $h_\kappa(0)\ge0$ for all $\kappa\in\mathcal Q$. Since $\eta_\kappa$ is the worst case over $\mathcal W$, \eqref{eq:cbf_enc} gives $\dot h_\kappa(t)\ge-\alpha_\kappa(h_\kappa(t))$ for every admissible evader input, and hence, by the comparison lemma~\cite[Lemma~3.4]{khalil2002nonlinear}, $h_\kappa(t)\ge0$ for all $\kappa\in\mathcal Q$ and $t\ge0$. Since $\sum_{\kappa\in\mathcal Q}h_\kappa=h_{\mathcal H}$, it follows that $h_\kappa(t)\le h_{\mathcal H}(t)$, and, since each $\alpha_\kappa$ is increasing, $\alpha_\kappa(h_\kappa(t))\le\alpha_\kappa(h_{\mathcal H}(t))$. Hence,
\begin{equation}\label{eq:hull_dot}
\begin{aligned}
  \dot h_{\mathcal H}(t)
  &=\sum_{\kappa\in\mathcal Q}\dot h_\kappa(t)
   \ge-\sum_{\kappa\in\mathcal Q}\alpha_\kappa\big(h_\kappa(t)\big)\\
  &\ge-\sum_{\kappa\in\mathcal Q}\alpha_\kappa\big(h_{\mathcal H}(t)\big)=:-\bar\alpha\big(h_{\mathcal H}(t)\big).
\end{aligned}
\end{equation}
Therefore, by the comparison lemma~\cite[Lemma~3.4]{khalil2002nonlinear}, $h_{\mathcal H}(t)\ge y(t)$, where $y(t)$ is the solution of $\dot y(t)=-\bar\alpha(y(t))$ with $y(0)=h_{\mathcal H}(0)>0$. Furthermore, since $\bar\alpha$ is locally Lipschitz with $\bar\alpha(0)=0$, there exists $L>0$ such that $\dot y(t)=-\bar\alpha(y(t))\ge-Ly(t)$, which gives $y(t)\ge y(0)e^{-Lt}$. Hence, $h_{\mathcal H}(t)\ge h_{\mathcal H}(0)e^{-Lt}>0$, i.e., $\mathcal H(t)$ is non-degenerate for all $t\ge0$.
\end{proof}

The proof uses only Assumption \ref{ass:initial} and the constraints \eqref{eq:cbf_enc}. For instance, if $\alpha_\kappa(s)=\beta s$ for all $\kappa\in\mathcal Q$, with $\beta>0$, then $\bar\alpha(s)=|\mathcal Q|\beta s$ in \eqref{eq:hull_dot}, so that $L=|\mathcal Q|\beta$ with $|\mathcal Q|=d+1$, which gives $A_{\mathcal H}(t)\ge A_{\mathcal H}(0)\,e^{-3\beta t}$ in 2D and $V_{\mathcal H}(t)\ge V_{\mathcal H}(0)\,e^{-4\beta t}$ in 3D. 

\textit{Feasibility of the encirclement constraints:}
The constraints \eqref{eq:cbf_enc} can be enforced only if admissible inputs satisfying them exist. To study this, let
\begin{equation}\label{eq:vel_sets}
\begin{aligned}
  \mathcal V_a(z_p^a)&:=\big\{C_a\big(f_a(z_p^a)+g_a(z_p^a)\,u_p^a\big)\ \big|\ u_p^a\in\mathcal U_a\big\},\\
  \mathcal V_e(z_e)&:=\big\{C_e\big(f_e(z_e)+g_e(z_e)\,u_e\big)\ \big|\ u_e\in\mathcal W\big\}
\end{aligned}
\end{equation}
denote the velocity sets of the pursuer $a\in[n]$ and of the evader, i.e.,
the sets of all instantaneous velocities that they can attain at their current states.
By~\eqref{eq:vel}, $v_a\in\mathcal V_a(z_p^a)$ and $v_e\in\mathcal V_e(z_e)$
for all admissible inputs.

Since $\mathcal V_a$ and $\mathcal V_e$ are affine images of the sets
$\mathcal U_a$ and $\mathcal W$, respectively, Assumption \ref{ass:inputs}
implies that both $\mathcal V_a$ and $\mathcal V_e$ are compact and convex.
Using \eqref{eq:vel}, \eqref{eq:lie_area}, \eqref{eq:lie_vol} and the definition of $\eta_\kappa$, the left-hand side of \eqref{eq:cbf_enc} equals
$\sum_{a\in\mathcal I_\kappa}(c^a_\kappa)^\top v_a
+\min_{v_e\in\mathcal V_e}(c^e_\kappa)^\top v_e$, where
$v_a=C_a(f_a+g_au_p^a)\in\mathcal V_a$. Since every $v_a\in\mathcal V_a$ is
produced by some $u_p^a\in\mathcal U_a$, choosing the inputs is equivalent to
choosing the velocities, and \eqref{eq:cbf_enc} can be written as
\begin{equation}\label{eq:cbf_vel}
  \sum_{a\in\mathcal I_\kappa}(c^a_\kappa)^\top v_a
  +\min_{v_e\in\mathcal V_e}(c^e_\kappa)^\top v_e\ \ge\ -\alpha_\kappa(h_\kappa),
\end{equation}
with $v_a\in\mathcal V_a$, $a\in\mathcal I_\kappa$. We say that the
encirclement constraints are \emph{jointly feasible} at a state if there exist
$v_a\in\mathcal V_a$, $a\in[n]$, such that \eqref{eq:cbf_vel} holds for all
$\kappa\in\mathcal Q$ at that state.

By \eqref{eq:cbf_vel}, the feasibility of the encirclement constraints depends
on the agents' dynamics only through their velocity sets.
For simplicity, to derive a necessary condition for feasibility, we make the following assumption on these sets.
\begin{assumption}[Position-independent velocity sets]\label{ass:posind}
The velocity set of each agent does not change when its position, i.e., the
components of its state selected by $C_i$ or $C_e$, changes while its
remaining state components are kept fixed.
\end{assumption}
Assumption \ref{ass:posind} holds, e.g., for single integrators, whose velocity
sets are constant, and for unicycle and Dubins vehicles, whose velocity sets
depend only on their heading.
Under this assumption, the following result gives a necessary condition on
the velocity sets for the joint feasibility of the encirclement constraints.
\begin{theorem}[Necessary condition for joint feasibility]\label{thm:nec}
Suppose Assumptions~\ref{ass:initial}, \ref{ass:inputs} and \ref{ass:posind}
hold. If the encirclement constraints are jointly feasible at every state at
which the evader is encircled but not captured, i.e., $\mathcal H$ is
non-degenerate, $h_\kappa\ge0$ for all $\kappa\in\mathcal Q$, and
$\|p_a-e\|>r_c$ for all $a\in[n]$, then
$\mathcal V_e(z_e)\subseteq\mathcal V_a(z_p^a)$ for every pursuer $a\in[n]$
and all states $z_p^a$ and $z_e$.
\end{theorem}
\begin{proof}
Joint feasibility at a state implies that each constraint \eqref{eq:cbf_vel}
can be satisfied on its own at that state. We show that this already implies
the claim. We give the proof for $d=2$; the case $d=3$ follows along the same
lines, with the evader on a face and the distances below replaced by areas of
triangles. Fix $(j,k)\in\mathcal P$; since every pursuer appears as $j$ in
some pair of $\mathcal P$, it suffices to show
$\mathcal V_e\subseteq\mathcal V_j$.

Since the constraints are feasible at every state at which the evader is
encircled but not captured, consider such a state at which the evader lies on
the edge $p_jp_k$, i.e., $h_{jk}=0$, while all pursuers are farther than $r_c$ from $e$. Such a state is encircled by Proposition~\ref{prop:areacert}, with $A_{\mathcal H}>0$, and hence is not excluded by Lemma \ref{lem:nondeg}.

Let $d_{ej}:=\|e-p_j\|$,
$d_{ek}:=\|e-p_k\|$ and $d_{jk}:=\|p_k-p_j\|=d_{ej}+d_{ek}$, let
$u_{jk}=[u_1,u_2]^\top:=(p_k-p_j)/d_{jk}$ be the unit vector directed from
$p_j$ to $p_k$, and let $\xi:=[u_2,\,-u_1]^\top$ be the unit vector normal to
the edge $p_jp_k$ directed outward from $\mathcal H$. Since the evader lies on the edge, $p_k-e=d_{ek}u_{jk}$ and
$e-p_j=d_{ej}u_{jk}$, i.e., $y_k-y_e=d_{ek}u_2$, $x_e-x_k=-d_{ek}u_1$,
$y_e-y_j=d_{ej}u_2$ and $x_j-x_e=-d_{ej}u_1$. Substituting these into
\eqref{eq:grad_area} gives
\begin{equation}\label{eq:grad_edge}
  c^j_{jk}=d_{ek}\,\xi,\,
  c^k_{jk}=d_{ej}\,\xi,\,
  c^e_{jk}=-(c^j_{jk}+c^k_{jk})=-d_{jk}\,\xi .
\end{equation}

Since the constraint \eqref{eq:cbf_vel} for $(j,k)$ is feasible at this state
and $\alpha_{jk}(h_{jk})=\alpha_{jk}(0)=0$, there exist $v_j\in\mathcal V_j$
and $v_k\in\mathcal V_k$ such that
\begin{equation}
  (c^j_{jk})^\top v_j+(c^k_{jk})^\top v_k
  +\min_{v_e\in\mathcal V_e}(c^e_{jk})^\top v_e\ \ge\ 0 . \nonumber
\end{equation}
Let $S_j:=\max_{v_j\in\mathcal V_j}\xi^\top v_j$,
$S_k:=\max_{v_k\in\mathcal V_k}\xi^\top v_k$ and
$S_e:=\max_{v_e\in\mathcal V_e}\xi^\top v_e$ denote the largest speeds of
pursuers $j$, $k$ and of the evader in the direction $\xi$. By
\eqref{eq:grad_edge}, $\min_{v_e\in\mathcal V_e}(c^e_{jk})^\top v_e
=-d_{jk}S_e$, $(c^j_{jk})^\top v_j\le d_{ek}S_j$ and
$(c^k_{jk})^\top v_k\le d_{ej}S_k$, so the existence of such $v_j$ and
$v_k$ implies $d_{ek}S_j+d_{ej}S_k\ge d_{jk}S_e$, i.e.,
\begin{equation}\label{eq:avg}
\frac{d_{ek}}{d_{jk}}\,S_j+\frac{d_{ej}}{d_{jk}}\,S_k\ \ge\ S_e .
\end{equation}

By Assumption~\ref{ass:posind}, $S_j$, $S_k$ and $S_e$ do not depend on the
positions of the agents, which we change while keeping their remaining state
components fixed. Hence, \eqref{eq:avg} holds for every placement of the
evader on the edge $p_jp_k$. Let $d_{ej}=2r_c$ and $d_{ek}=\ell$. Then
\eqref{eq:avg} reads
\begin{equation}
  \frac{\ell}{\ell+2r_c}\,S_j+\frac{2r_c}{\ell+2r_c}\,S_k\ \ge\ S_e, \nonumber
\end{equation}
and letting $\ell\to\infty$ yields
\begin{equation}\label{eq:support}
  S_j\ \ge\ S_e .
\end{equation}
Since the edge $p_jp_k$ can be oriented arbitrarily, \eqref{eq:support} holds
for every unit vector $\xi$. Hence, every $v_e\in\mathcal V_e$ satisfies
$\xi^\top v_e\le S_e\le S_j=\max_{v_j\in\mathcal V_j}\xi^\top v_j$ for every
unit vector $\xi$, and, since $\mathcal V_j$ is convex and closed,
\cite[Thm.~13.1]{ref_rockefellar_rockafellar1970convex} gives
$v_e\in\mathcal V_j$. Thus, $\mathcal V_e(z_e)\subseteq\mathcal V_j(z_p^j)$,
and since the remaining state components of pursuer $j$ and of the evader were
arbitrary, this holds for all states $z_p^j$ and $z_e$.
\end{proof}
By Theorem \ref{thm:nec}, if the evader can attain an instantaneous
velocity that some pursuer $a\in[n]$ cannot, i.e., $\mathcal V_e\not\subseteq\mathcal V_a$, then the encirclement constraints
are not jointly feasible at some state at which the evader is encircled
but not captured, irrespective of the choice of $\alpha_\kappa$.

Next, we formulate CBF constraints for inter-pursuer collision avoidance and static obstacle avoidance.
\subsection{Collision and Static Obstacle Avoidance Constraints} \label{sec:cbf_col}
\textit{Inter-pursuer collision avoidance:}
Recall from
Section~\ref{sec:collision} that collisions between pursuers $i$ and $j$
are avoided through the candidate CBF $h^c_{ij}$ in \eqref{eq:h_col},
with the candidate safe set $\mathcal{C}^c_{ij}$ in
\eqref{eq:coll_safe_set}. Differentiating \eqref{eq:h_col} along
\eqref{eq:dyn_p} yields
\begin{equation}\label{eq:col_dot}
  \dot h^c_{ij}=\!\!\sum_{a\in\{i,j\}}\!\!\big(L_{f_a}h^c_{ij}
  +L_{g_a}h^c_{ij}\,u_p^a\big),
\end{equation}
where $L_{f_a}h^c_{ij}=(\nabla_{p_a}h^c_{ij})^\top C_af_a$ and
$L_{g_a}h^c_{ij}=(\nabla_{p_a}h^c_{ij})^\top C_ag_a$, with
$\nabla_{p_i}h^c_{ij}=-\nabla_{p_j}h^c_{ij}=2(p_i-p_j)$. 
Since $h^c_{ij}$ does not depend on the evader, \eqref{eq:cbf_cond} reduces
to
\begin{equation}\label{eq:cbf_col}
  \sum_{a\in\{i,j\}}\!\big(L_{f_a}h^c_{ij}+L_{g_a}h^c_{ij}\,u_p^a\big)
  \ge-\alpha^c_{ij}(h^c_{ij}),
\end{equation}
for all $i,j\in[n]$ with $i<j$, where $\alpha^c_{ij}$ is a locally Lipschitz
extended class-$\mathcal K_\infty$ function associated with $h^c_{ij}$.
Next, we obtain the CBF constraint for static obstacle avoidance.

\textit{Static obstacle avoidance:} Similarly, recall from
Section~\ref{sec:collision} that obstacle avoidance is encoded by the
candidate CBF $h^o_{ib}$ in \eqref{eq:h_obs}, with the candidate safe set
$\mathcal{C}^o_{ib}$ in \eqref{eq:obs_safe_set}. Differentiating
\eqref{eq:h_obs} along \eqref{eq:dyn_p} yields
\begin{equation}\label{eq:obs_dot}
  \dot h^o_{ib}=L_{f_i}h^o_{ib}+L_{g_i}h^o_{ib}\,u_p^i,
\end{equation}
where $L_{f_i}h^o_{ib}=(\nabla_{p_i}h^o_{ib})^\top C_if_i$ and
$L_{g_i}h^o_{ib}=(\nabla_{p_i}h^o_{ib})^\top C_ig_i$, with
$\nabla_{p_i}h^o_{ib}=2(p_i-c_b)$. Applying \eqref{eq:cbf_cond} yields
\begin{equation}\label{eq:cbf_obs}
  L_{f_i}h^o_{ib}+L_{g_i}h^o_{ib}\,u_p^i\ge-\alpha^o_{ib}(h^o_{ib}),
\end{equation}
for all $i\in[n]$ and $b\in[M]$, where $\alpha^o_{ib}$ is a locally
Lipschitz extended class $\mathcal{K}_\infty$ function associated with $h^o_{ib}$. 

For any $h\in\{h_\kappa,h^c_{ij},h^o_{ib}\}$, with $h(t)$ denoting its value along the closed-loop trajectory, if $h(0)\ge0$, a locally Lipschitz controller satisfying the corresponding constraint among \eqref{eq:cbf_enc}, \eqref{eq:cbf_col} and \eqref{eq:cbf_obs} yields, by the comparison lemma~\cite[Lemma~3.4]{khalil2002nonlinear}, $h(t)\ge0$ for all $t\ge0$ and every admissible evader input. Since $h_\kappa(0)\ge0$ by Assumption~\ref{ass:initial} and the labelling, Lemma \ref{lem:nondeg} and Propositions \ref{prop:areacert}--\ref{prop:volcert} then imply that the evader remains encircled for all $t\ge0$. Remark~\ref{rem:reldeg2d} applies analogously to $h_{jkl}$, $h^c_{ij}$ and $h^o_{ib}$.

Having derived all the CBF constraints, we next combine them into a single
centralized optimization problem.
\subsection{Centralized CBF-Based Optimization Problem}\label{sec:central_opt}
Let $u_{\mathrm{nom}}^i$ denote the nominal input of pursuer $i\in[n]$, designed to provide capture guarantees. The centralized CBF-based safety filter computes the inputs of all pursuers jointly by minimally modifying the nominal inputs subject to the CBF constraints derived in Sections~\ref{sec:cbf_enc}--\ref{sec:cbf_col}, i.e., as the solution of
\begin{subequations}\label{eq:central_opt}
\begin{align}
  & \min_{\{u_p^i\in\mathbb{R}^{n_u}\}_{i=1}^{n}}\  \sum_{i=1}^{n}\big\|u_p^i-u_{\mathrm{nom}}^i\big\|_2^2 \label{eq:opt_obj} \\
 & \, \, \, \text{s.t.}\ \ L_{\tilde f_\kappa}h_\kappa+\!\!\sum_{a\in\mathcal{I}_\kappa}\!\!
     L_{\tilde g_a}h_\kappa\,u_p^a+\eta_\kappa\ge-\alpha_\kappa(h_\kappa), \label{eq:opt_enc}\\
  & \quad \ \ \sum_{a\in\{i,j\}}\!\!\big(L_{f_a}h^c_{ij}+L_{g_a}h^c_{ij}\,u_p^a\big)
     \ge-\alpha^c_{ij}(h^c_{ij}), \label{eq:opt_col}\\
  & \quad \quad \ L_{f_i}h^o_{ib}+L_{g_i}h^o_{ib}\,u_p^i\ge-\alpha^o_{ib}(h^o_{ib}), \label{eq:opt_obs} \\
  & \quad \quad \ u_p^i\in\mathcal{U}_i, \label{eq:opt_inp}
\end{align}
\end{subequations}
where \eqref{eq:opt_enc} holds for all $\kappa\in\mathcal Q$,
\eqref{eq:opt_col} for all $i,j\in[n]$ with $i<j$, \eqref{eq:opt_obs} for all
$i\in[n]$ and $b\in[M]$, and \eqref{eq:opt_inp} for all $i\in[n]$.

\begin{remark}[Nominal controller]\label{rem:nominal}
The formulation \eqref{eq:central_opt} does not depend on the specific
choice of the nominal controller $u_{\mathrm{nom}}^i$ used in the
objective function \eqref{eq:opt_obj}. In the case studies of
Section~\ref{sec:results}, which consider examples of different
control-affine agent dynamics, we adopt nominal controllers with
capture guarantees from the literature for the corresponding
dynamics.
\end{remark}

The encirclement constraints \eqref{eq:opt_enc} and the collision
avoidance constraints \eqref{eq:opt_col} couple the inputs of the
pursuers in $\mathcal{I}_\kappa$ and of the pair $\{i,j\}$,
respectively, whereas \eqref{eq:opt_obs} and \eqref{eq:opt_inp} involve
only the input of a single pursuer. Hence, no pursuer can enforce a
coupled constraint on its own, and \eqref{eq:central_opt} requires the
inputs of all pursuers to be computed jointly. 
This motivates a distributed controller, presented in the next section, in which each pursuer computes only its own input from its measurement of the evader's state and the states and auxiliary variables of its neighbors.

\section{Distributed CBF-Based Controller Design}\label{sec:distributed}
In this section, we present a distributed implementation of
\eqref{eq:central_opt}, in which each pursuer computes only its own input.
To this end, we leverage the distributed framework for network
optimization problems with shared constraints proposed in
\cite{mestres2024distributed}. We first note that \eqref{eq:central_opt} can
be cast in the form of \cite[eq.~(16)]{mestres2024distributed}, in which
the objective is a sum of individual costs and each coupled constraint is
a sum of individual shares.

Let the constraints \eqref{eq:opt_enc}--\eqref{eq:opt_inp} be indexed by
$\nu\in[N_c]$, where $N_c$ is their total number and each collision
avoidance constraint is counted once, since
$\mathcal{C}^c_{ij}=\mathcal{C}^c_{ji}$. 
For each $\nu\in[N_c]$, let $\mathcal{G}_\nu$ denote the subgraph of $\mathcal{G}$ induced by the pursuers whose inputs appear in constraint $\nu$, i.e., the subgraph whose vertex set $\mathcal{V}(\mathcal{G}_\nu)$ consists of these pursuers and whose edges are all the edges of $\mathcal{G}$ among them. For instance, $\mathcal{V}(\mathcal{G}_\nu)=\mathcal{I}_\kappa$ if $\nu$ is the encirclement constraint $\kappa\in\mathcal{Q}$, $\mathcal{V}(\mathcal{G}_\nu)=\{i,j\}$ if $\nu$ is the collision avoidance constraint between pursuers $i$ and $j$, and $\mathcal{V}(\mathcal{G}_\nu)=\{i\}$ if $\nu$ is an obstacle avoidance or input constraint of pursuer $i$.
Similar to \cite{mestres2024distributed}, we make the following assumption.
\begin{assumption}[Connected constraint subgraphs]\label{ass:conn}
The subgraph $\mathcal{G}_\nu$ is connected for each $\nu\in[N_c]$.
\end{assumption}

Assumption \ref{ass:conn} ensures that the pursuers sharing a constraint
can coordinate their shares, since, by Assumption~\ref{ass:info}, they
exchange information only along the links among them. It holds,
e.g., when $\mathcal{G}$ is complete\footnote{In 3D, the encirclement
constraints and obstacle constraints alone also satisfy Assumption \ref{ass:conn} when $\mathcal{G}$ is
a cycle, since the three pursuers of each face are then connected
through a path, whereas the collision avoidance
constraints require the pursuers involved to be neighbors.\label{fn:graph}}. Constraints involving a single pursuer satisfy it
trivially.

Additionally, we express the input constraint as $\mathcal{U}_i=\{u_p^i\mid q_i(u_p^i)\le 0\}$, with the inequality understood componentwise, for a function $q_i$ whose components are convex and continuously differentiable with locally Lipschitz gradients, e.g., $q_i(u_p^i)=\|u_p^i\|^2-\bar v_i^2$ for a speed bound $\bar v_i$. Each component of $q_i$ is treated as a separate constraint $\nu$, which, similar to the obstacle avoidance constraint, involves only the input of pursuer $i$. Then, \eqref{eq:central_opt} can be written as
\begin{subequations}\label{eq:gen_opt}
\begin{align}
  & \min_{\{u_p^a\in\mathbb{R}^{n_u}\}_{a=1}^{n}}\ \sum_{a=1}^{n}J_a\big(z_p^a,z_e,u_p^a\big)\\
  & \, \, \, \text{s.t.}\ \ \sum_{a\in\mathcal{V}(\mathcal{G}_\nu)}\psi^\nu_a\big(z_p^{\mathcal{N}_a},z_e,u_p^a\big)\le 0,\quad \nu\in[N_c],
\end{align}
\end{subequations}
where $J_a(z_p^a,z_e,u_p^a):=\|u_p^a-u_{\mathrm{nom}}^a\|_2^2$,
$z_p^{\mathcal{N}_a}:=\{z_p^b\}_{b\in\mathcal{N}_a\cup\{a\}}$ denotes the
states available to pursuer $a$, and $\psi^\nu_a$ is the share of pursuer
$a$ in constraint $\nu$, which contains only the input of pursuer $a$
and is chosen such that the sum of the shares over
$\mathcal{V}(\mathcal{G}_\nu)$ recovers constraint\footnote{Each share $\psi^\nu_a$ may depend on the states of all pursuers in $\mathcal{V}(\mathcal{G}_\nu)$. If these pursuers are pairwise neighbors, e.g., when $\mathcal{G}$ is complete, each pursuer computes its own share. Otherwise, e.g., for an encirclement constraint in 3D, i.e., a face of the tetrahedron, when $\mathcal{G}$ is a cycle, two of the three pursuers of the face, say $j$ and $l$, are not neighbors, but both are neighbors of the third pursuer $k$; then pursuer $k$ computes the coefficients of the shares of $j$ and $l$, which are affine in their inputs, and sends them to pursuers $j$ and $l$, respectively, which is consistent with Assumption \ref{ass:info}.}
$\nu$. For instance, in the case of the encirclement constraint $\kappa$, we take,
\begin{equation}\label{eq:share}
  \psi^\kappa_a\big(z_p^{\mathcal{N}_a},z_e,u_p^a\big):=-L_{\tilde g_a}h_\kappa\,u_p^a
  -\frac{L_{\tilde f_\kappa}h_\kappa+\eta_\kappa+\alpha_\kappa(h_\kappa)}{|\mathcal{I}_\kappa|},
\end{equation}
i.e., each pursuer keeps its own input term, and the terms independent of
the inputs are split equally among the pursuers in $\mathcal{I}_\kappa$,
where $|\mathcal{I}_\kappa|=d$ corresponds to two pursuers in 2D and
three in 3D.
The shares of the collision avoidance constraints are obtained
analogously, whereas for the obstacle avoidance and input constraints,
which involve a single pursuer, the share is the constraint itself.

We henceforth denote $z_p:=\operatorname{col}(z_p^1,\dots,z_p^n)\in\mathbb{R}^{nn_p}$ and $u_p:=\operatorname{col}(u_p^1,\dots,u_p^n)\in\mathbb{R}^{nn_u}$, and let $\mathcal S\subseteq\mathbb{R}^{nn_p}\times\mathbb{R}^{n_e}$ denote the set of $(z_p,z_e)$ that lie in all candidate safe sets, i.e., such that $\tilde z_\kappa\in\mathcal C_\kappa$ for all $\kappa\in\mathcal Q$, $(z_p^i,z_p^j)\in\mathcal C^c_{ij}$ for all $i,j\in[n]$ with $i<j$, and $z_p^i\in\mathcal C^o_{ib}$ for all $i\in[n]$ and $b\in[M]$. Since none of these sets depends on time, $\mathcal S$ is a fixed subset of $\mathbb{R}^{nn_p}\times\mathbb{R}^{n_e}$, the joint state space of the pursuers and the evader; only the trajectory $(z_p(t),z_e(t))$ varies with time. 

Problem \eqref{eq:gen_opt} depends on both the pursuers' states $z_p$ and the evader's state $z_e$. Since its objective is strongly convex in $u_p$ and its constraints are convex in $u_p$, it has a unique solution at every $(z_p,z_e)\in\mathcal S$ at which it is feasible. We let $u_p^\star$ map each such state to this solution, and denote by $u_p^{a,\star}$ its component corresponding to pursuer $a$.
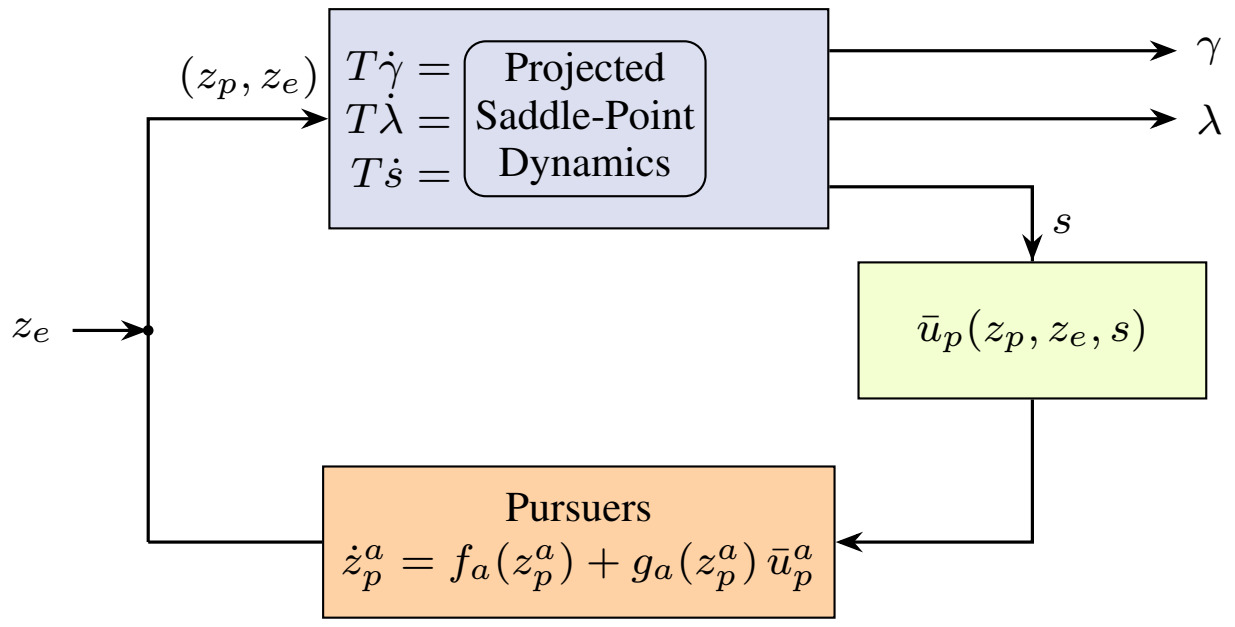
\begin{figure}[t]
\centering
\begin{tikzpicture}[font=\footnotesize,
  arr/.style={-{Stealth[length=1.8mm]},semithick},
  ln/.style={semithick}]
\node[draw,fill=cyan!25!blue!12,minimum width=3.3cm,minimum height=1.45cm] (spd) at (1.75,2.35) {};
\node[anchor=west,align=right,inner sep=1pt] (lhs) at ([xshift=2pt]spd.west)
  {$T\dot\gamma=$\\[1pt]$T\dot\lambda=$\\[1pt]$T\dot s=$};
\node[draw,rounded corners=4pt,fill=cyan!25!blue!12,align=center,inner sep=2pt,anchor=west]
  at ([xshift=1pt]lhs.east) {Projected\\Saddle-Point\\Dynamics};
\draw[arr] ([yshift=4.5mm]spd.east) -- ++(2.3,0) node[right]{$\gamma$};
\draw[arr] (spd.east) -- ++(2.3,0) node[right]{$\lambda$};
\node[draw,fill=green!25!yellow!18,minimum width=2.3cm,minimum height=0.9cm] (loc) at (4.75,0.95)
  {$\bar u_p(z_p,z_e,s)$};
\draw[ln] ([yshift=-4.5mm]spd.east) -| node[pos=0.75,right]{$s$} ([xshift=0mm]loc.north) ;
\draw[arr] ([yshift=-4.5mm]spd.east -| loc.north) -- (loc.north);
\node[draw,fill=orange!35,minimum width=3.3cm,minimum height=1.0cm,align=center] (pur) at (1.75,-0.45)
  {Pursuers\\[1pt]$\dot z_p^a=f_a(z_p^a)+g_a(z_p^a)\,\bar u_p^a$};
\draw[arr] (loc.south) |- (pur.east);
\draw[ln] (pur.west) -- ++(-1.15,0) coordinate (fb);
\draw[arr] (fb) |- node[pos=0.78,above]{$(z_p,z_e)$} (spd.west);
\draw[arr] ([xshift=-5mm]fb |- 0,0.95) node[left]{$z_e$} -- (fb |- 0,0.95);
\fill (fb |- 0,0.95) circle (1pt);
\end{tikzpicture}
\caption{Block diagram of \eqref{eq:spd}. The blue block updates $\gamma$, $\lambda$ and $s$ using the projected saddle-point dynamics of the regularized problem \eqref{eq:reg_opt}. In parallel, the pursuers are driven by the distributed controller $\bar u_p$, given by the solutions of the local problems \eqref{eq:loc_opt}.}
\label{fig:spd}
\end{figure}

We now present the distributed algorithm of \cite{mestres2024distributed}, which we leverage to solve \eqref{eq:gen_opt} using only communication between neighbors. To this end, we let $\mathcal{N}_a^\nu:=\mathcal{N}_a\cap\mathcal{V}(\mathcal{G}_\nu)$ denote the neighbors of pursuer $a$ in $\mathcal{G}_\nu$, and let $\mathcal{L}_a:=\{\nu\in[N_c]\mid a\in\mathcal{V}(\mathcal{G}_\nu)\}$ denote the constraints that involve pursuer $a$. The algorithm is described in the following steps.\\
\textbf{\textit{1) Constraint mismatch variables:}} Following
\cite{mestres2024distributed}, we assign to each pursuer
$a\in\mathcal{V}(\mathcal{G}_\nu)$ a scalar constraint-mismatch variable
$s_a^\nu\in\mathbb{R}$ for each $\nu\in[N_c]$, and collect these variables
in $s\in\mathbb{R}^{N_s}$, where $N_s:=\sum_{a\in[n]}|\mathcal{L}_a|$.
Problem \eqref{eq:gen_opt} is then reformulated as
\begin{subequations}\label{eq:reg_opt}
\begin{align}
&\min_{u_p\in\mathbb{R}^{nn_u},\,s\in\mathbb{R}^{N_s}}\ \sum_{a=1}^{n}J_a(z_p^a,z_e,u_p^a)+\frac{\varepsilon}{2}\|s\|_2^2\\
&\ \ \text{s.t.}\ \psi^\nu_a(z_p^{\mathcal{N}_a},z_e,u_p^a)+\!\!\sum_{b\in\mathcal{N}_a^\nu}\!\!\big(s_a^\nu-s_b^\nu\big)\le 0,\label{eq:mis_row}
\end{align}
\end{subequations}
for all $a\in\mathcal{V}(\mathcal{G}_\nu)$ and $\nu\in[N_c]$, where
$\varepsilon>0$. Each constraint \eqref{eq:mis_row} involves only the input
of a single pursuer and the mismatch variables of its neighbors. For
$\varepsilon=0$, \eqref{eq:reg_opt} has the same optimal inputs as
\eqref{eq:gen_opt} \cite[Prop.~2.1]{mestres2024distributed}, and the
regularization term makes the optimal mismatch variables unique. We let
$u_p^{\star,\varepsilon}$ and $s^{\star,\varepsilon}$ map each
$(z_p,z_e)\in\mathcal{S}$ at which \eqref{eq:gen_opt} is feasible to the solution of \eqref{eq:reg_opt}. If
$u_p^\star$ and $u_p^{\star,\varepsilon}$ are continuous, then
$u_p^{\star,\varepsilon}$ is arbitrarily close to $u_p^\star$ on any compact
set of such states for sufficiently small $\varepsilon$
\cite[Lemma~1.1]{mestres2024distributed}.\\
\textbf{\textit{2) Local problems:}} For a fixed $s$, \eqref{eq:reg_opt}
decouples into the local problems
\begin{equation}\label{eq:loc_opt}
\min_{u_p^a\in\mathbb{R}^{n_u}}\ J_a(z_p^a,z_e,u_p^a)
\ \ \text{s.t.}\ \eqref{eq:mis_row}\ \text{for all}\ \nu\in\mathcal{L}_a,
\end{equation}
$a\in[n]$. We let $\bar u_p^a$ map each $(z_p,z_e,s)$, with $(z_p,z_e)\in\mathcal{S}$, at which \eqref{eq:loc_opt} is feasible
to its solution, and
$\bar u_p:=\operatorname{col}(\bar u_p^1,\dots,\bar u_p^n)$. Since
\eqref{eq:loc_opt} involves only the evader's state and the states and
mismatch variables of pursuer $a$ and its neighbors, which are available to
pursuer $a$ by Assumption~\ref{ass:info}, the controller $\bar u_p$ is
distributed. However, it recovers the optimal input only at the optimal
mismatch variables, i.e.,
$\bar u_p\big(z_p,z_e,s^{\star,\varepsilon}(z_p,z_e)\big)=u_p^{\star,\varepsilon}(z_p,z_e)$
\cite{mestres2024distributed}, which are unknown to the pursuers.\\
\textbf{\textit{3) Projected saddle-point dynamics:}} The pursuers therefore
compute $s^{\star,\varepsilon}$ via the projected saddle-point dynamics of
\eqref{eq:reg_opt}, run at a faster rate than the pursuer dynamics. Each
pursuer $a$ maintains a copy $\gamma_a\in\mathbb{R}^{n_u}$ of its input,
used only within the negotiation, and a multiplier $\lambda_a^\nu\ge0$ of
\eqref{eq:mis_row} for each $\nu\in\mathcal{L}_a$. With a timescale
separation parameter $T>0$, the interconnection with the pursuer
dynamics reads
\begin{subequations}\label{eq:spd}
\begin{align}
T\dot\gamma_a&=-\nabla_{\gamma_a}J_a(z_p^a,z_e,\gamma_a)\nonumber\\
&\quad-\sum_{\nu\in\mathcal{L}_a}\lambda_a^\nu\,\nabla_{\gamma_a}\psi^\nu_a(z_p^{\mathcal{N}_a},z_e,\gamma_a),\label{eq:spd_g}\\
T\dot s_a^\nu&=-\varepsilon s_a^\nu-\sum_{b\in\mathcal{N}_a^\nu}\big(\lambda_a^\nu-\lambda_b^\nu\big),\label{eq:spd_s}\\
T\dot\lambda_a^\nu&=\Big[\psi^\nu_a(z_p^{\mathcal{N}_a},z_e,\gamma_a)+\!\!\sum_{b\in\mathcal{N}_a^\nu}\!\!\big(s_a^\nu-s_b^\nu\big)\Big]^+_{\lambda_a^\nu},\label{eq:spd_l}\\
\dot z_p^a&=f_a(z_p^a)+g_a(z_p^a)\,\bar u_p^a(z_p,z_e,s),\label{eq:spd_plant}
\end{align}
\end{subequations}
for all $a\in[n]$ and $\nu\in\mathcal{L}_a$, where $[x]^+_\lambda:=x$ if
$\lambda>0$ and $[x]^+_\lambda:=\max\{0,x\}$ if $\lambda=0$. A smaller
$T$ corresponds to a faster negotiation. Each pursuer exchanges only
$s_a^\nu$ and $\lambda_a^\nu$ with its neighbors in $\mathcal{G}_\nu$ and
applies $\bar u_p^a$, as its input, as illustrated in
Fig.~\ref{fig:spd}. For fixed $(z_p,z_e)$,
\eqref{eq:spd_g}--\eqref{eq:spd_l} converge to a saddle point of the
Lagrangian of \eqref{eq:reg_opt}, so that $s\to s^{\star,\varepsilon}$
\cite[Thm.~5.1]{cherukuri2017role}.
\subsection{Properties of the Distributed Controller}\label{sec:dist_props}
Since the distributed controller is adopted from \cite{mestres2024distributed}, we summarize here only the properties relevant to our setting and refer to \cite{mestres2024distributed} for the proofs. The cost $J_a(z_p^a,z_e,u_p^a)=\|u_p^a-u_{\mathrm{nom}}^a\|_2^2$ is strongly convex in $u_p^a$, and each share $\psi^\nu_a$
is convex and continuously differentiable in $u_p^a$, as required
in~\cite[Assumption~1]{mestres2024distributed}, since the CBF constraints \eqref{eq:opt_enc}--\eqref{eq:opt_obs} are affine in the inputs and the components of $q_a$ in $\mathcal U_a=\{u_p^a\mid q_a(u_p^a)\le0\}$ are convex with locally Lipschitz gradients.
The results of \cite{mestres2024distributed} are further based on three main assumptions.
First, \eqref{eq:gen_opt} must be feasible at every state, and \eqref{eq:loc_opt} at every state and for every value of the mismatch variables~\cite[Assumptions~2 and~3]{mestres2024distributed}. Second, the solution $\bar u_p^a$ of \eqref{eq:loc_opt} must be available to pursuer $a$ instantaneously~\cite[Assumption~4]{mestres2024distributed}, which is a reasonable abstraction, since \eqref{eq:loc_opt} is a small convex program. Third, the optimizers must be locally Lipschitz~\cite[Assumption~5]{mestres2024distributed}, which ensures that the closed-loop system \eqref{eq:spd} has unique solutions. Sufficient conditions for this are given
in~\cite{ref_lipschitz_mestres2025regularity,ref_lipschitz_morris2015continuity}.

At any state at which \eqref{eq:gen_opt} is feasible, problem \eqref{eq:loc_opt} is feasible at $s=s^{\star,\varepsilon}$, since $(u_p^{\star,\varepsilon},s^{\star,\varepsilon})$ solves \eqref{eq:reg_opt}, so that the component of $u_p^{\star,\varepsilon}$ corresponding to pursuer
$a$ is a feasible point.
It is hence often feasible when $s$ is close to $s^{\star,\varepsilon}$ \cite[Remark~5.1]{mestres2024distributed}, and warm-starting \eqref{eq:spd_g}--\eqref{eq:spd_l} from the previous control period helps keep $s$ close to $s^{\star,\varepsilon}$. Guaranteeing the joint feasibility of multiple CBF constraints at all times \cite{ref_feasibility_multcsbf_Automatica_xu2018constrained,ref_2024_TAC_feasibility_isaly2024feasibility}, including input constraints \cite{ref_CDC22_CBF_multiple_input_constraint_tan2022compatibility}, is in general challenging,
and even more so in robust settings with unknown inputs \cite{ref_robust_CBF_2022_cortez2021robust, ref_robustCBF_Automatica_24_mestres2024feasibility}; addressing it remains open for future work. Instead, we examine feasibility numerically through various case studies in Section~\ref{sec:results}.

\begin{remark}[Safety of the distributed controller]\label{rem:dist_safety}
Summing \eqref{eq:mis_row} over $\mathcal{V}(\mathcal{G}_\nu)$ cancels the
mismatch terms and recovers constraint $\nu$ of \eqref{eq:gen_opt}, which,
by \eqref{eq:share}, includes the worst-case evader term $\eta_\kappa$ for
the encirclement constraints. Hence, whenever the local problems \eqref{eq:loc_opt} are feasible, the distributed controller $\bar u_p$ satisfies all constraints of \eqref{eq:gen_opt}, including the input constraints $\bar u_p^a\in\mathcal{U}_a$, $a\in[n]$, for any value of the mismatch variables $s$, i.e., also before the negotiation in \eqref{eq:spd_g}--\eqref{eq:spd_l} has converged~\cite[Prop.~5.3(i)]{mestres2024distributed}. Consequently, if $(z_p(0),z_e(0))\in\mathcal{S}$ and, along the trajectories of \eqref{eq:spd}, \eqref{eq:loc_opt} remains feasible and $\bar u_p$ is locally Lipschitz, then, by the comparison lemma~\cite[Lemma~3.4]{khalil2002nonlinear}, Lemma~\ref{lem:nondeg} and
Propositions~\ref{prop:areacert}--\ref{prop:volcert}, $(z_p(t),z_e(t))\in\mathcal{S}$ for all $t\ge0$ and every admissible evader
input, i.e., the evader remains encircled and the pursuers avoid collisions
with each other and with the obstacles.
\end{remark}
\begin{remark}[Optimality and capture]\label{rem:capture}
By Remark~\ref{rem:dist_safety}, safety does
not rely on the convergence of the negotiation, which only determines how
close $\bar u_p$ is to $u_p^{\star,\varepsilon}$, and hence to the nominal
input. \cite[Prop.~5.3(ii)]{mestres2024distributed} establishes tracking of
$u_p^{\star,\varepsilon}$ along closed-loop trajectories that settle at an
asymptotically stable equilibrium. In our setting, the trajectories instead
terminate at capture under an unknown evader input, and we therefore
compare the gap in performance between the distributed and centralized filters
numerically with the help of a case study in Section \ref{sec:results}. Furthermore, CBF-based filters do
not, in general, preserve the capture guarantees of the nominal controller
and may introduce undesirable equilibria \cite{reis2020control}. Conditions
under which they retain the stability properties of a nominal controller are given
in~\cite{mestres2022optimization,ref_robustCBF_Automatica_24_mestres2024feasibility},
and extending them to capture under unknown evader strategies remains open for future work.
We evaluate capture numerically in Section \ref{sec:results}.
\end{remark}
In the next section, we consider a few case studies with different
control-affine pursuer dynamics to evaluate the performance under the
proposed CBF-based controller.
\section{Simulation Results} \label{sec:results}
In this section, we illustrate the proposed distributed CBF-based
controller through case studies with standard control-affine agent models
in two and three dimensions against several representative evader
policies. All simulations are carried out in Python, and the convex
programs \eqref{eq:central_opt} and \eqref{eq:loc_opt} are solved with
MOSEK through CVXPY. 
Furthermore, we present a software-in-the-loop (SITL) case study that validates the controller in Gazebo using ROS\,2 (Section \ref{sec:res3d}). Videos of all case studies, including the SITL runs, are available at \url{https://distributed-pursuit-rcbf.github.io/}. All important parameters that vary across different case studies are listed in Table \ref{tab:params}.

\begin{figure*}[t!]
   \centering
   \begin{subfigure}{\textwidth}
      \centering
      \snap{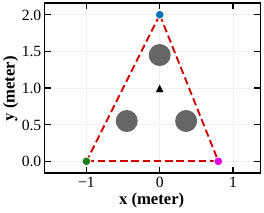}{0.00}\hfill
      \snap{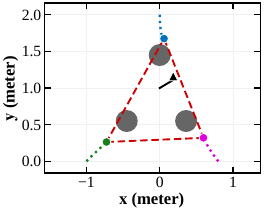}{0.38}\hfill
      \snap{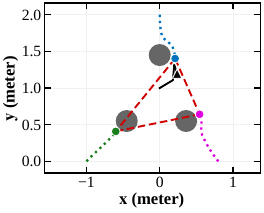}{0.78}\hfill
      \snap{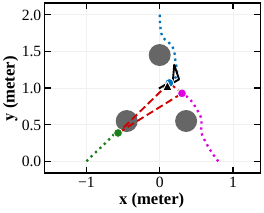}{1.16}
      \caption{Random policy}\label{fig:snap2d_rp}
   \end{subfigure}

   \vspace{4pt}
   \begin{subfigure}{\textwidth}
      \centering
      \snap{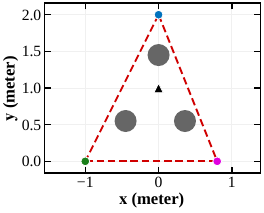}{0.00}\hfill
      \snap{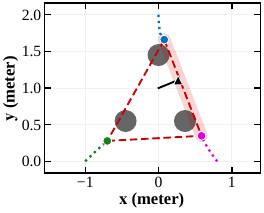}{0.41}\hfill
      \snap{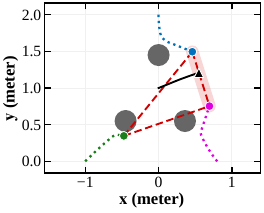}{0.84}\hfill
      \snap{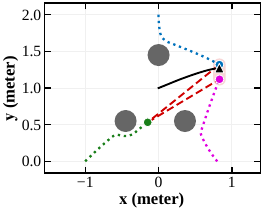}{1.25}
      \caption{Closest link policy}\label{fig:snap2d_clp}
   \end{subfigure}

   \vspace{2pt}
   \begin{subfigure}{\textwidth}
      \centering
      \snap{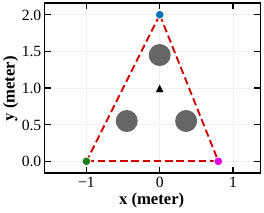}{0.00}\hfill
      \snap{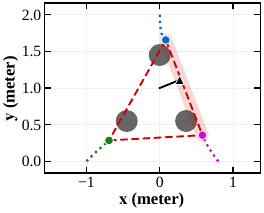}{0.42}\hfill
      \snap{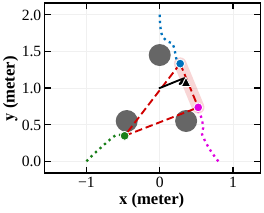}{0.84}\hfill
      \snap{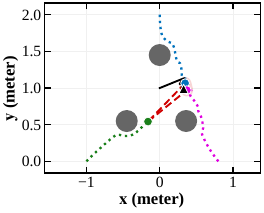}{1.26}
      \caption{Switching policy}\label{fig:snap2d_sp}
   \end{subfigure}

   \vspace{2pt}
   \snaplegend
   \caption{Snapshots of three SI pursuers in 2D under the distributed
   CBF-based controller, with three static obstacles,
   against (a) the random policy, (b) the closest link policy, and
   (c) the switching policy of the evader. In all three cases, the evader
   remains encircled and is captured at $t=1.16$\,s, $t=1.25$\,s,
   and $t=1.26$\,s, respectively.}
   \label{fig:snap2d}
\end{figure*}


\begin{figure*}[t!]
   \centering
   \begin{subfigure}[t]{0.33\textwidth}
      \centering
      \includegraphics[width=0.9\linewidth]{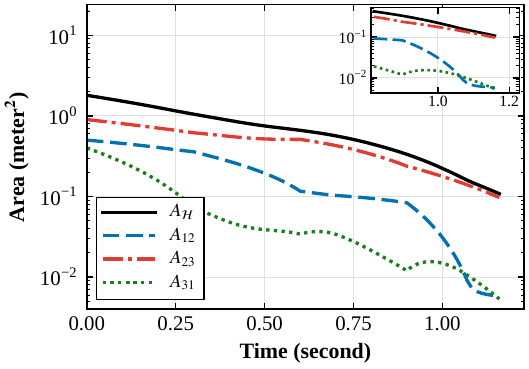}
      \caption{Random policy}
      \label{fig:areas_rp}
   \end{subfigure}\hfill
   \begin{subfigure}[t]{0.33\textwidth}
      \centering
      \includegraphics[width=0.9\linewidth]{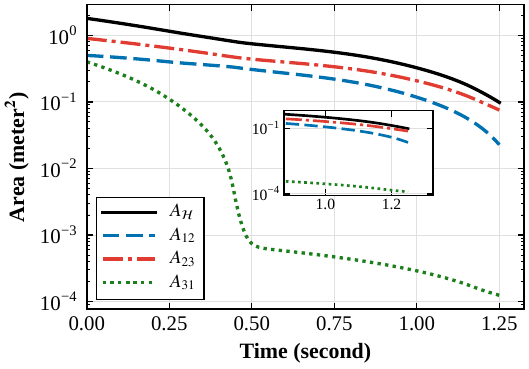}
      \caption{Closest link policy}
      \label{fig:areas_clp}
   \end{subfigure}\hfill
   \begin{subfigure}[t]{0.33\textwidth}
      \centering
      \includegraphics[width=0.9\linewidth]{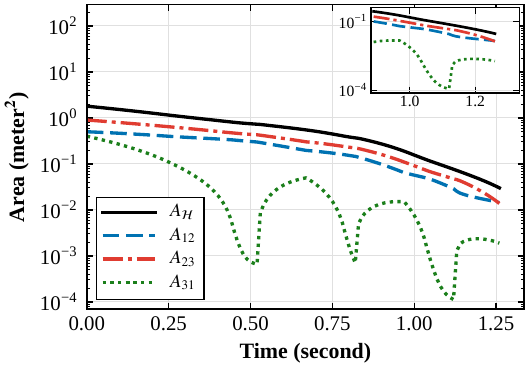}
      \caption{Switching policy}
      \label{fig:areas_sp}
   \end{subfigure}

   \caption{Evolution of the signed areas under different policies.
   The areas $A_{jk}$ for all $(j,k)\in\mathcal{P}$ and $A_{\mathcal{H}}$ remain non-negative,
   i.e., the evader remains encircled.}
   \label{fig:areas_2d}
\end{figure*}
Throughout this section, we choose linear extended class $\mathcal{K}_\infty$
functions, i.e., $\alpha_\kappa(h)=\beta h$ for the encirclement constraints,
$\alpha^c_{ij}(h)=\beta_c h$ for the collision avoidance constraints, and
$\alpha^o_{ib}(h)=\beta_o h$ for the obstacle avoidance constraints, where
the gains $\beta$, $\beta_c$ and $\beta_o$ have units of s$^{-1}$, since
$\dot h$ and $\alpha(h)$ must have the same units. In all case studies, we use $\beta=50$\,s$^{-1}$, $\beta_c=\beta_o=10$\,s$^{-1}$, the regularization parameter $\varepsilon=10^{-3}$ and the timescale parameter $T=10^{-4}$.

We now consider case studies in which the evader is modeled as a single
integrator (SI) and the pursuers as SI in $\mathbb{R}^2$ or $\mathbb{R}^3$, or
as unicycle vehicles in $\mathbb{R}^2$.
The SI dynamics of the evader and the pursuers read
\begin{subequations}\label{eq:si}
\begin{align}
  \dot e   &=u_e,    \label{eq:si_e}\\
  \dot p_i &=u_p^i,  \label{eq:si_p}
\end{align}
\end{subequations}
respectively, where $\|u_e\|\le\mu_m$, $\|u_p^i\|\le v_{\max}$,
$e\in\mathbb{R}^d$, $p_i\in\mathbb{R}^d$, $d\in\{2,3\}$, and $\mu_m$ and
$v_{\max}$ denote the maximum speeds of the evader and the pursuers,
respectively.

\begin{table}[t]
\centering
\caption{Parameters that differ between the case studies.}
\label{tab:params}
\setlength{\tabcolsep}{4pt}
\begin{tabular}{lccc}
\hline
 & SI 2D & SI 3D & Unicycle \\
\hline
$v_{\max}$ [m/s] & $1$ & $1$ & $0.1$ \\
$\mu_m$ [m/s] & $0.7$ & $0.7$ & $0.07$ \\
$R_b$ [m] & $0.15$ & $0.4$ & $0.2$ \\
$\delta_o$ [m] & $0.031$ & $0.031$ & $0.061$ \\
$D_b$ [m] & $0.201$ & $0.451$ & $0.281$ \\
\hline
\end{tabular}
\end{table} 

Except in the SITL case study of Section \ref{sec:res3d}, the capture radius is $r_c=0.05$\,m, the collision radius is $r=0.02$\,m, and the safety margin in Definition \ref{def:col} is $\delta_c=10^{-3}$\,m, so that $D=0.041$\,m.
Each pursuer $i$ has one static obstacle on its initial line of sight to the evader, centered at $c_i=0.45\,p_i(0)+0.55\,e(0)$, so that $M=n$ and the nominal pursuit drives the pursuer into it. All values were tuned to keep \eqref{eq:central_opt} and \eqref{eq:loc_opt} feasible and allow capture.


\begin{figure*}[t!]
   \centering
   \begin{subfigure}[t]{0.485\textwidth}
      \centering
      \includegraphics[width=\linewidth]{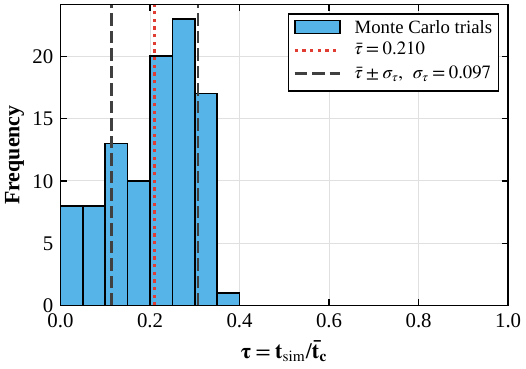}
     \caption{Comparison with the nominal bound \eqref{eq:capture_bound_LCSS}}
      \label{fig:mc_2d}
   \end{subfigure}\hfill
   \begin{subfigure}[t]{0.485\textwidth}
      \centering
      \includegraphics[width=\linewidth]{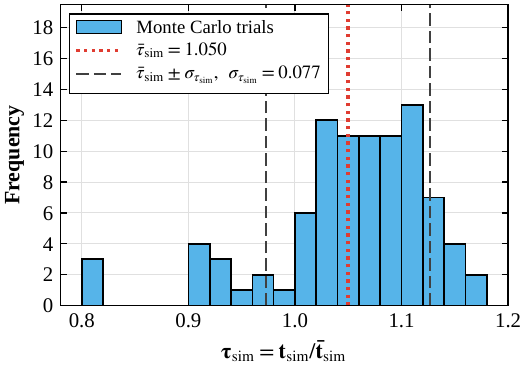}
      \caption{Comparison with the proposed strategy in \cite{ref_patra2026encirclement}}
      \label{fig:mc_2d_lcss}
   \end{subfigure}
   \caption{Monte Carlo results for SI agents in 2D over $100$ trials
   against the closest link policy, without obstacles and collision
   avoidance constraints, where $t_{\rm sim}$ is the capture time under the
   proposed filter. (a)~$t_{\rm sim}$ compared with the bound $\bar t_c$ in
   \eqref{eq:capture_bound_LCSS}. (b)~$t_{\rm sim}$ compared with the
   capture time $\bar t_{\rm sim}$ under the strategy
   of~\cite{ref_patra2026encirclement} from the same initial conditions.}
   \label{fig:mc_2d_all}
\end{figure*}
\subsection{Single-Integrator Agents in 2D}\label{sec:res2d}
Here, we consider $n=3$ pursuers and an evader whose dynamics evolve as \eqref{eq:si} in $\mathbb{R}^2$. The SI pursuer \eqref{eq:si_p} in $\mathbb{R}^2$ is kinematically
equivalent to the model used in \cite{ref_patra2026encirclement}, with the following dynamics: 
\begin{equation}\label{eq:si_polar}
  \dot x_i=v_p^i\cos\theta_i,\,\, \dot y_i=v_p^i\sin\theta_i,
\end{equation}
where the speed $v_p^i\in[0,v_{\max}]$ and the heading $\theta_i\in[0,2\pi)$
are its inputs.
Since every
pair of pursuers shares an encirclement constraint,
Assumption \ref{ass:conn} requires the graph $\mathcal{G}$ to be the complete graph $\mathcal{K}_3$. The pursuers' initial positions are chosen as $p_1(0)=(0,2)$, $p_2(0)=(-1,0)$ and $p_3(0)=(0.8,0)$, and the evader's initial position as $e(0)=(0,1)$ (in meters), which lies inside $\mathcal{H}(0)$, so that $\mathcal{P}=\{(1,2),(2,3),(3,1)\}$. 
The encirclement constraint \eqref{eq:cbf2d}, with $c^j_{jk}$, $c^k_{jk}$ and
$c^e_{jk}$ from \eqref{eq:grad_area} and $\eta_{jk}=-\mu_m\|c^e_{jk}\|
=-\mu_m\|p_j-p_k\|$, then reads
\begin{equation}\label{eq:cbf2d_si}
  (c^j_{jk})^\top u_p^j+(c^k_{jk})^\top u_p^k\ \ge\
  \mu_m\|p_j-p_k\|-\beta A_{jk},
\end{equation}
for all $(j,k)\in\mathcal{P}$.

\subsubsection{Nominal Controller}\label{sec:nominal_2D_SI}
As the nominal controller, we use pure pursuit
\begin{equation}\label{eq:pure_pursuit}
  u_{\mathrm{nom}}^i=v_{\max}\,\frac{e-p_i}{\|e-p_i\|}.
\end{equation}
When this controller is used in isolation, without the safety filter, the
evader is captured within
\begin{equation}\label{eq:capture_bound_LCSS}
   t_c\le\bar t_c:=\frac{L(0)-3r_c}{3(v_{\max}-\mu_m)},
\end{equation}
where $L(t):=\sum_{i\in[3]}\|p_i(t)-e(t)\|$~\cite[Thm.~2]{ref_patra2026encirclement}.

\subsubsection{Numerical Simulations} \label{sec:numerics_2D_SI}
We report results for the following three evader policies, adapted
from \cite{ref_patra2026encirclement}:
\begin{enumerate}[label=\arabic*),leftmargin=*]
\item \emph{Random policy (RP):} The evader mimics a human-like evader
  that moves erratically in unpredictable directions, with its input
  chosen online by a human operator.
\item \emph{Closest link policy (CLP):} The evader moves at full speed
  along the outward normal of the nearest edge $p_jp_k$ of $\mathcal{H}$,
  i.e., in the direction that decreases $A_{jk}$ fastest, and, once very
  close to this edge, keeps pushing outward in an attempt to leave
  $\mathcal{H}$ through it. This policy challenges encirclement most
  directly.
\item \emph{Switching policy (SP):} The evader first moves towards the
  nearest edge as under CLP and, once very close to it, alternates every
  $0.15$\,s between pushing outward and moving toward the interior of
  $\mathcal{H}$.
\end{enumerate}

Fig. \ref{fig:snap2d} shows that, under all three policies, the pursuers
steer around the obstacles, keep the evader encircled, and capture it at
$t=1.16$\,s, $1.25$\,s and $1.26$\,s, respectively. Under CLP, the evader
comes very close to the edge $p_3p_1$ within about $0.4$\,s, after which
$A_{31}$ remains close to zero, whereas all signed areas, and hence
$A_{\mathcal H}$, remain positive until capture
(Fig. \ref{fig:areas_clp}). 
Under SP, $A_{31}$ drops to the order of $10^{-4}$\,m$^2$ whenever the
evader is very close to the edge $p_3p_1$ and recovers whenever it moves
toward the interior (Fig. \ref{fig:areas_sp}). Similarly, under RP, all
signed areas remain non-negative throughout (Fig. \ref{fig:areas_rp}).

We perform $100$ Monte Carlo trials under CLP, without obstacles and collision avoidance constraints, with the pursuers' initial positions fixed
as above and the evader's initial position drawn at random inside
$\mathcal{H}(0)$. The bound $\bar t_c$ in \eqref{eq:capture_bound_LCSS}
holds for both pure pursuit and the encirclement-guaranteed strategy
of~\cite[Thm.~2]{ref_patra2026encirclement}. Although this bound is not guaranteed to hold under the proposed filter, we verify numerically in Fig. \ref{fig:mc_2d} whether it is satisfied over random trials. We find that all the constraints
remain jointly feasible in every trial until capture, and Fig. \ref{fig:mc_2d}
shows that capture occurs within $0.4\,\bar t_c$; thus, the bound holds in all trials.

Fig. \ref{fig:mc_2d_lcss} further compares the capture times
$t_{\rm sim}$ of the proposed approach with the actual capture times
$\bar t_{\rm sim}$ of the encirclement-guaranteed strategy
of \cite{ref_patra2026encirclement} from the same initial conditions. The
ratio $\tau_{\rm sim}=t_{\rm sim}/\bar t_{\rm sim}$ lies between $0.80$ and $1.16$, with
mean $\bar \tau_{\rm sim}=1.05$, i.e., the two encirclement-guaranteed approaches capture the
evader in comparable times in all trials.
\begin{figure*}[t!]
   \centering
   \begin{subfigure}{\textwidth}
      \centering
      \snap{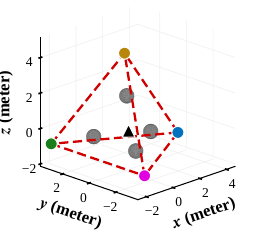}{0.00}\hfill
      \snap{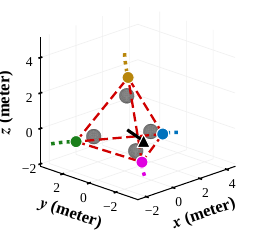}{1.38}\hfill
      \snap{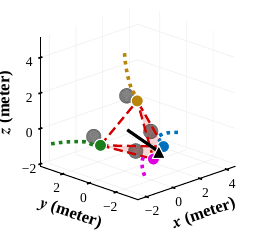}{2.80}\hfill
      \snap{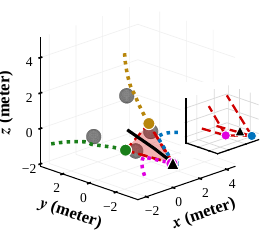}{4.18}
      \caption{Bisector edge policy}\label{fig:snap3d_bep}
   \end{subfigure}

   \vspace{4pt}
   \begin{subfigure}{\textwidth}
      \centering
      \snap{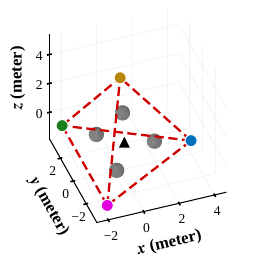}{0.00}\hfill
      \snap{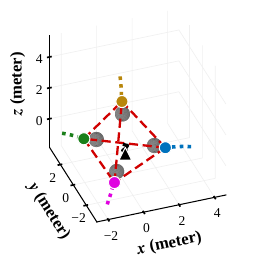}{1.56}\hfill
      \snap{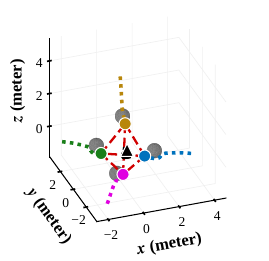}{3.16}\hfill
      \snap{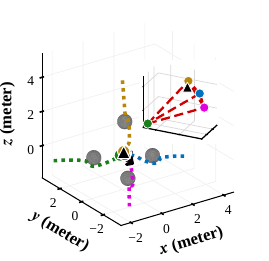}{4.72}
      \caption{Random policy}\label{fig:snap3d_rp}
   \end{subfigure}

   \vspace{2pt}
   \begin{subfigure}{\textwidth}
      \centering
      \snap{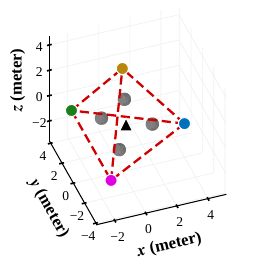}{0.00}\hfill
      \snap{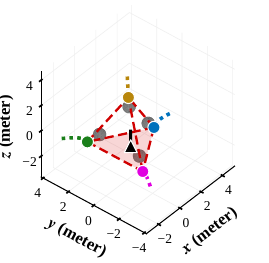}{1.68}\hfill
      \snap{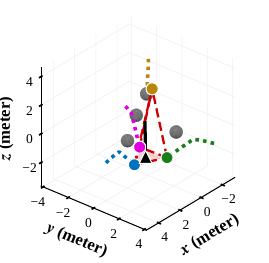}{3.44}\hfill
      \snap{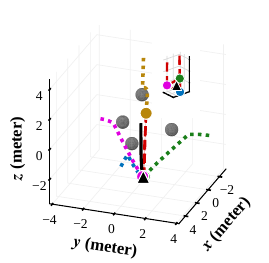}{5.12}
      \caption{Normal policy}\label{fig:snap3d_np}
   \end{subfigure}

   \vspace{2pt}
   \snaplegendKfour
   \caption{Snapshots of four SI pursuers in 3D under the distributed
   CBF-based controller, with four static obstacles,
   against (a) the bisector edge policy, (b) the random policy and (c) the normal policy of the
   evader. In all three cases, the evader remains encircled and is captured at
   $t=4.18$\,s, $t=4.72$\,s and $t=5.12$\,s, respectively.}
   \label{fig:snap3d}
\end{figure*}
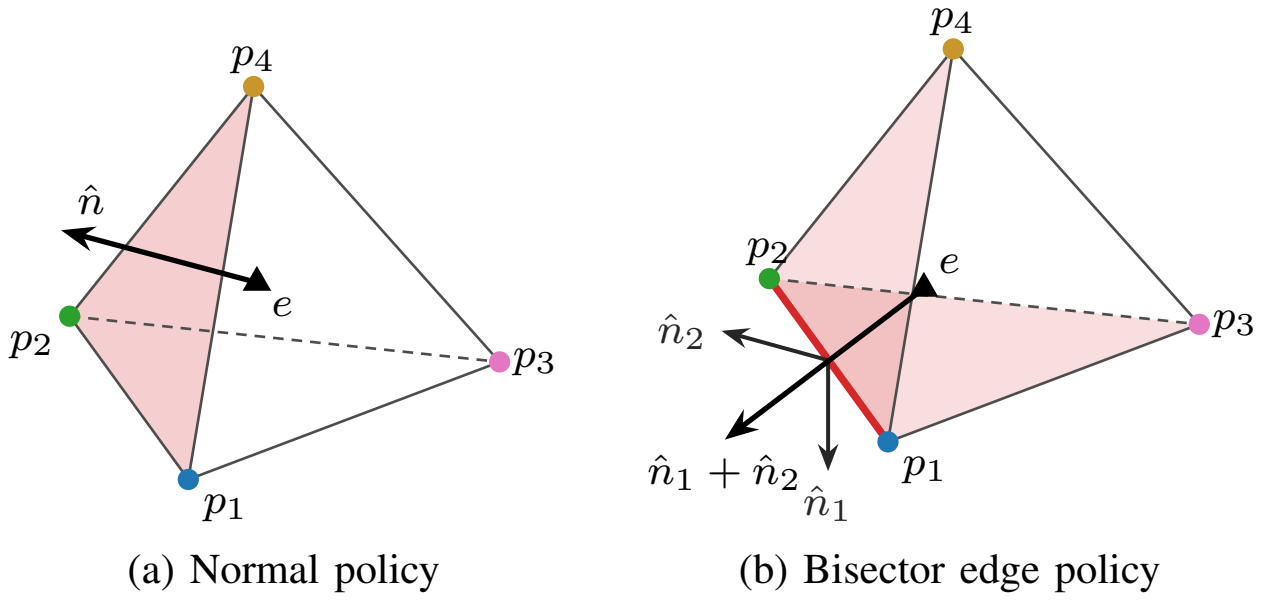
\begin{figure}[t!]
  \centering
  \tikzset{
    agent/.style={circle,fill=#1,inner sep=0pt,minimum size=4pt},
    edgeline/.style={black!70,line width=0.5pt},
    hidden/.style={black!70,line width=0.5pt,dash pattern=on 2pt off 1.5pt},
    move/.style={-{Stealth[length=2.2mm]},line width=1pt},
    normal/.style={-{Stealth[length=1.8mm]},black!85,line width=0.75pt},
    evader/.pic={\fill (0,0.11) -- (-0.095,-0.055) -- (0.095,-0.055) -- cycle;},
  }
  \begin{subfigure}[b]{0.49\columnwidth}\centering
    \begin{tikzpicture}[scale=0.72,font=\footnotesize]
      \coordinate (p1) at (-0.54,-0.88); \coordinate (p2) at (-1.63,0.62);
      \coordinate (p3) at (2.32,0.20);   \coordinate (p4) at (0.06,2.73);
      \coordinate (e)  at (0.09,0.93);   \coordinate (n)  at (-1.71,1.41);
      \fill[colact,opacity=0.22] (p1) -- (p4) -- (p2) -- cycle;
      \draw[edgeline] (p1) -- (p2) (p1) -- (p3) (p1) -- (p4)
                      (p2) -- (p4) (p3) -- (p4);
      \draw[hidden] (p2) -- (p3);
      \draw[move] (e) -- (n) node[above right=-1pt] {$\hat n$};
      \pic at (e) {evader}; \node[below right=-1pt] at (e) {$e$};
      \foreach \i/\pos in {1/below right,2/below left,3/right,4/above}
        {\node[agent=colp\i] at (p\i) {}; \node[\pos=-1pt] at (p\i) {$p_\i$};}
    \end{tikzpicture}
    \caption{Normal policy}\label{fig:np}
  \end{subfigure}\hfill
  \begin{subfigure}[b]{0.49\columnwidth}\centering
    \begin{tikzpicture}[scale=0.72,font=\footnotesize]
      \coordinate (p1) at (-0.54,-0.88); \coordinate (p2) at (-1.63,0.62);
      \coordinate (p3) at (2.32,0.20);   \coordinate (p4) at (0.06,2.73);
      \coordinate (m)  at (-1.09,-0.13);
      \coordinate (n1) at (-1.09,-1.15); \coordinate (n2) at (-2.07,0.14);
      \coordinate (e)  at (-0.21,0.53);  \coordinate (b)  at (-2.04,-0.86);
      \fill[colact,opacity=0.15] (p1) -- (p2) -- (p3) -- cycle;
      \fill[colact,opacity=0.15] (p1) -- (p4) -- (p2) -- cycle;
      \draw[edgeline] (p1) -- (p3) (p1) -- (p4) (p2) -- (p4) (p3) -- (p4);
      \draw[hidden] (p2) -- (p3);
      \draw[colact,line width=1.4pt] (p1) -- (p2);
      \draw[normal] (m) -- (n1) node[below=-1pt,black!85] {$\hat n_1$};
      \draw[normal] (m) -- (n2) node[left=-1pt,black!85] {$\hat n_2$};
      \draw[move] (e) -- (b) node[below=-1pt] {$\hat n_1+\hat n_2$};
      \pic at (e) {evader}; \node[above right=-1pt] at (e) {$e$};
      \foreach \i/\pos in {1/below right,2/above,3/right,4/above}
        {\node[agent=colp\i] at (p\i) {}; \node[\pos=-1pt] at (p\i) {$p_\i$};}
    \end{tikzpicture}
    \caption{Bisector edge policy}\label{fig:bep}
  \end{subfigure}
  \caption{Evader policies in 3D. (a)~Under NP, the evader moves along the
    unit outward normal $\hat n$ of the nearest face of $\mathcal{H}$. (b)~Under BEP,
    the evader moves along $\hat n_1+\hat n_2$, the bisector of the unit outward normals
    $\hat n_1$ and $\hat n_2$ of the two faces sharing the nearest edge of $\mathcal{H}$.}
  \label{fig:policies3d}
\end{figure}

\subsection{Single-Integrator Agents in 3D} \label{sec:res3d}
Next, we consider $n=4$ pursuers and an evader whose dynamics evolve as
\eqref{eq:si} in $\mathbb{R}^3$, where encirclement is certified by the
signed volumes $V_{jkl}$, $(j,k,l)\in\mathcal{T}$. Since every pair of
pursuers shares a collision avoidance constraint,
Assumption \ref{ass:conn} requires $\mathcal{G}$ to be the complete graph
$\mathcal{K}_4$, which we use unless stated otherwise. Additionally, we present one case study in which $\mathcal{G}$ is the cycle graph $\mathcal{C}_4$, without the collision avoidance constraints, so that Assumption \ref{ass:conn} is satisfied (footnote \ref{fn:graph}).

The pursuers' initial positions are chosen as $p_1(0)=(4,0,-1)$,
$p_2(0)=(-2,-3.5,-1)$, $p_3(0)=(-2,3.5,-1)$ and $p_4(0)=(0,0,4.5)$, so that
$V(p_1p_2p_3p_4)>0$ and
$\mathcal{T}=\{(1,2,3),(1,3,4),(1,4,2),(2,4,3)\}$. The evader's initial
position is $e(0)=(0.2,-0.1,0.1)$, which lies inside $\mathcal{H}(0)$.
All positions are in meters.

With $c^j_{jkl}$, $c^k_{jkl}$, $c^l_{jkl}$ and $c^e_{jkl}$ from \eqref{eq:grad_vol} and
$\eta_{jkl}=-\mu_m\|c^e_{jkl}\|=-\mu_m\|(p_k-p_j)\times(p_l-p_j)\|$,
the encirclement constraint \eqref{eq:cbf3d} reads
\begin{equation}\label{eq:cbf3d_si}
  \sum_{a\in\{j,k,l\}}(c^a_{jkl})^\top u_p^a\ \ge\
  \mu_m\|(p_k-p_j)\times(p_l-p_j)\|-\beta V_{jkl},
\end{equation}
for all $(j,k,l)\in\mathcal{T}$.
\begin{figure*}[t!]
   \centering
   \begin{subfigure}[t]{0.32\textwidth}
      \centering
      \includegraphics[width=\linewidth]{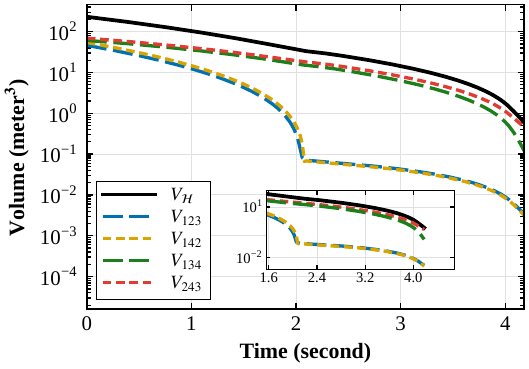}
      \caption{Bisector edge policy}
      \label{fig:vol_bep}
   \end{subfigure}\hfill
   \begin{subfigure}[t]{0.32\textwidth}
      \centering
      \includegraphics[width=\linewidth]{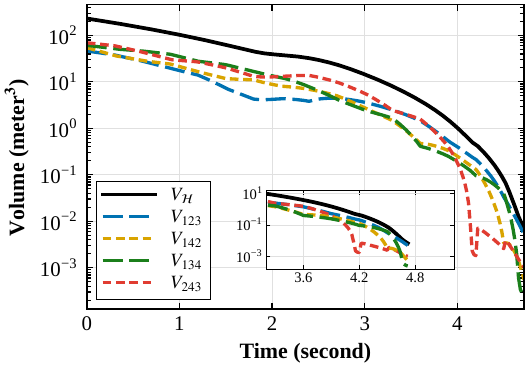}
      \caption{Random policy}
      \label{fig:vol_rp}
   \end{subfigure}\hfill
   \begin{subfigure}[t]{0.32\textwidth}
      \centering
      \includegraphics[width=\linewidth]{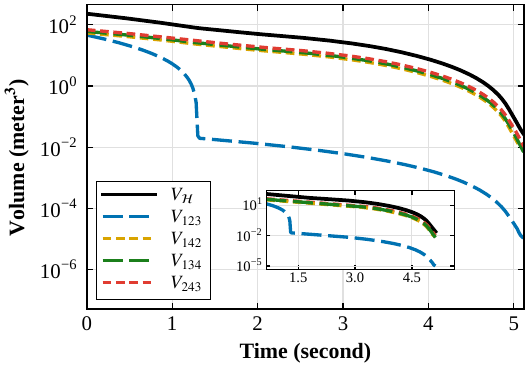}
      \caption{Normal policy}
      \label{fig:vol_np}
   \end{subfigure}

   \caption{Signed volumes for SI agents in 3D. The
   insets (zoom in near capture) show that all face volumes remain positive until capture, i.e., the evader remains encircled.}
   \label{fig:volumes_3d}
\end{figure*}
\subsubsection{Nominal Controller}
As in Section~\ref{sec:res2d}, we use pure
pursuit~\eqref{eq:pure_pursuit} as the nominal controller. When this
controller is used in isolation, without the safety filter, it can be shown
by the same arguments as in~\cite[Thm.~2]{ref_patra2026encirclement} that
the evader is captured within
\begin{equation}\label{eq:capture_bound_3d}
  t_c\le \bar t_c:=\frac{L(0)-4r_c}{4(v_{\max}-\mu_m)},
\end{equation}
where $L(t):=\sum_{i\in[4]}\|p_i(t)-e(t)\|$.
\begin{figure}[t!]
   \centering
   \includegraphics[width=\columnwidth]{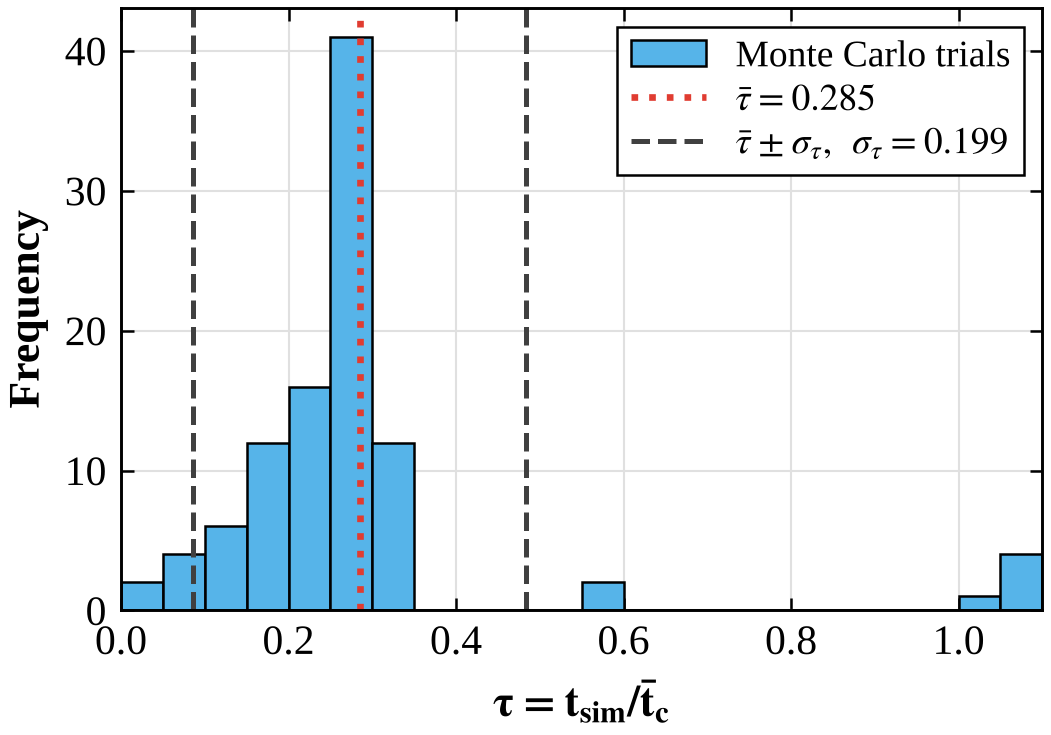}
   \caption{Ratio $t_{\rm sim}/\bar t_c$ for SI agents in 3D over $100$ Monte Carlo trials against the bisector edge policy without obstacles and collision avoidance constraints, where $t_{\rm sim}$ is the capture time under the proposed filter and $\bar t_c$ is the bound \eqref{eq:capture_bound_3d} for pure pursuit. Every trial ends in capture, $95$ of them within $0.6\,\bar t_c$ (mean $0.29$, standard deviation $0.20$); in the remaining five, the ratio slightly exceeds one, as this bound need not hold under the filter.}
   \label{fig:mc_bep}
\end{figure}
\begin{figure*}[t!]
   \centering
   \begin{subfigure}{0.32\textwidth}
      \centering
      \includegraphics[width=\linewidth]{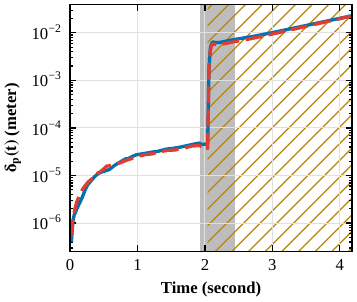}
      \caption{Position gap}\label{fig:cd_pos}
   \end{subfigure}\hfill
   \begin{subfigure}{0.32\textwidth}
      \centering
      \includegraphics[width=\linewidth]{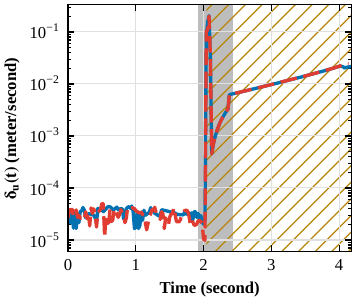}
      \caption{Input gap}\label{fig:cd_input}
   \end{subfigure}\hfill
   \begin{subfigure}{0.32\textwidth}
      \centering
      \includegraphics[width=\linewidth]{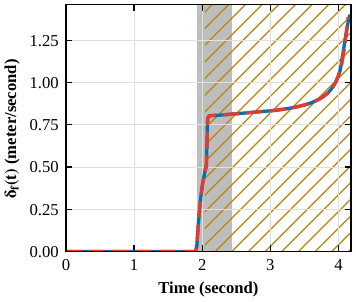}
      \caption{Filter intervention}\label{fig:cd_filter}
   \end{subfigure}

   \vspace{2pt}
   \cendistlegend
   \caption{Distributed vs centralized CBF filter for SI agents in 3D under
   the bisector edge policy, over $\mathcal K_4$ and $\mathcal C_4$.
   (a)~Position gap $\delta_p(t)$, the largest distance between the positions of any pursuer in the distributed and centralized runs. (b)~Input gap $\delta_u(t)$, the largest gap between the distributed input $\bar u_p^a$ and the centralized input $u_p^{a,\star}$. (c)~Filter intervention $\delta_f(t)$, the largest deviation of $\bar u_p^a$ from the nominal input $u_{\rm nom}^a$. While the filter is inactive, $\delta_p$ and $\delta_u$ are below $10^{-4}$. Once the constraints become active at $t\approx2$\,s, apart from a brief transient at activation, $\delta_u$ remains about
   two orders of magnitude below $\delta_f$, and $\delta_p$ stays on the order of $10^{-2}$\,m. The results over $\mathcal K_4$ and $\mathcal C_4$ nearly coincide.}
   \label{fig:cen_vs_dist}
\end{figure*}
\subsubsection{Numerical Simulations} \label{sec:numerics_3D_SI}
\begin{figure}[t]
  \centering
  \tikzset{
    pnode/.style={circle,draw=#1,fill=#1!15,line width=0.8pt,
                  minimum size=6.5mm,inner sep=0pt,font=\footnotesize},
    link/.style={line width=0.8pt,black!70},
  }
  \begin{subfigure}[b]{0.45\columnwidth}\centering
    \begin{tikzpicture}
      \node[pnode=colp1] (1) at (0,0)     {$p_1$};
      \node[pnode=colp2] (2) at (1.7,0)   {$p_2$};
      \node[pnode=colp3] (3) at (1.7,1.7) {$p_3$};
      \node[pnode=colp4] (4) at (0,1.7)   {$p_4$};
      \draw[link] (1)--(2) (2)--(3) (3)--(4) (4)--(1) (1)--(3) (2)--(4);
    \end{tikzpicture}
    \caption{$\mathcal G=\mathcal K_4$}\label{fig:graph_k4}
  \end{subfigure}\hfill
  \begin{subfigure}[b]{0.45\columnwidth}\centering
    \begin{tikzpicture}
      \node[pnode=colp1] (1) at (0,0)     {$p_1$};
      \node[pnode=colp2] (2) at (1.7,0)   {$p_2$};
      \node[pnode=colp3] (3) at (1.7,1.7) {$p_3$};
      \node[pnode=colp4] (4) at (0,1.7)   {$p_4$};
      \draw[link] (1)--(2) (2)--(3) (3)--(4) (4)--(1);
    \end{tikzpicture}
    \caption{$\mathcal G=\mathcal C_4$}\label{fig:graph_c4}
  \end{subfigure}
  \caption{Communication graphs among the four pursuers in 3D. (a)~The
    complete graph $\mathcal K_4$, required when all constraints are
    enforced. (b)~The cycle graph $\mathcal C_4$, which satisfies
    Assumption~\ref{ass:conn} for the encirclement and obstacle avoidance
    constraints, since the three pursuers of every face are connected by a
    path.}
  \label{fig:graphs}
\end{figure}
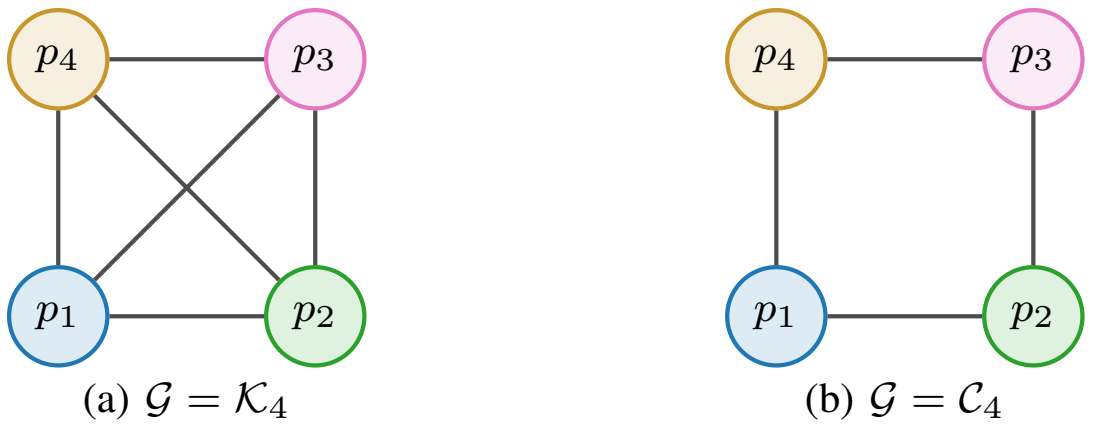
Apart from RP, described in Section~\ref{sec:numerics_2D_SI}, we consider
the following two evader policies, illustrated in
Fig. \ref{fig:policies3d}:
\begin{enumerate}[label=\arabic*),leftmargin=*]
\item \emph{Normal policy (NP):} The evader moves at full speed along the
  outward normal of the nearest face $\mathcal F_{jkl}$ of $\mathcal{H}$
  and, once very close to this face, keeps pushing outward in an attempt
  to leave $\mathcal{H}$ through it.
\item \emph{Bisector edge policy (BEP):} The evader moves at full speed
  along the bisector of the unit outward normals of the two faces sharing the
  nearest edge $p_jp_k$ of $\mathcal{H}$ and, once very close to this
  edge, i.e., to both faces sharing it, keeps pushing outward in an
  attempt to leave $\mathcal{H}$ through it. This is expected to be
  demanding for the pursuers, since it drives the signed volumes of both
  faces close to zero at once.
\end{enumerate}
\begin{figure}[t]
  \centering
  \begin{tikzpicture}[
  font=\footnotesize, >={Stealth[length=3.5pt]}, node distance=5mm and 18mm,
  blk/.style={draw, rounded corners=2pt, align=center, minimum height=8.5mm,
              inner sep=2pt, fill=white},
  grp/.style={draw, rounded corners=3pt, dashed, inner sep=3pt},
  lab/.style={font=\scriptsize, align=center, inner sep=1pt}]
  \node[blk, minimum width=24mm] (cbf)
       {Distributed\\ safety filter\\ \eqref{eq:loc_opt}, \eqref{eq:spd}, 15\,Hz};
  \node[blk, minimum width=24mm, below=of cbf] (ev)
       {Evader policy};
  \node[blk, minimum width=21mm, right=of cbf] (px4p)
       {PX4 SITL $\times 4$\\ offboard vel.};
  \node[blk, minimum width=21mm, right=of ev] (px4e)
       {PX4 SITL\\ evader};
  \node[blk, anchor=west, minimum width=15mm, minimum height=24mm]
       (gz) at ($(px4p.east)!0.5!(px4e.east)+(4mm,0)$)
       {Gazebo\\ Harmonic\\[2pt] x500\\ $\times 5$};
  \begin{scope}[on background layer]
    \node[grp, fit=(cbf)(ev), name=ros, label={[lab]above:ROS\,2 Jazzy}] {};
  \end{scope}
  \draw[<->] (cbf.south) -- node[lab, right]{$p_a,\,e$} (ev.north);
  \draw[->] ([yshift=1.6mm]cbf.east) -- node[lab, above]{$\bar u^{a}_{p}$} ([yshift=1.6mm]px4p.west);
  \draw[<-] ([yshift=-1.6mm]cbf.east) -- node[lab, below]{$p_a$} ([yshift=-1.6mm]px4p.west);
  \draw[->] ([yshift=1.6mm]ev.east) -- node[lab, above]{$u_e$} ([yshift=1.6mm]px4e.west);
  \draw[<-] ([yshift=-1.6mm]ev.east) -- node[lab, below]{$e$} ([yshift=-1.6mm]px4e.west);
  \draw[<->] (px4p.east) -- (px4p.east -| gz.west);
  \draw[<->] (px4e.east) -- (px4e.east -| gz.west);
  \coordinate (m1) at ($(cbf.east)!0.5!(px4p.west)$);
  \coordinate (m2) at ($(ev.east)!0.5!(px4e.west)$);
  \node[lab] at ($(ros.east|-m1)!0.5!(px4e.west|-m2)$) {uXRCE-DDS};
\end{tikzpicture}
  \caption{Architecture of the SITL validation. The ROS\,2 node computes the
    pursuers' inputs with the distributed controller and the evader's input
    with its policy, and sends them as velocity setpoints over uXRCE-DDS to
    five PX4 SITL instances, which fly the x500 quadrotors in Gazebo and
    return their positions.}
  \label{fig:sitl_arch}
\end{figure}
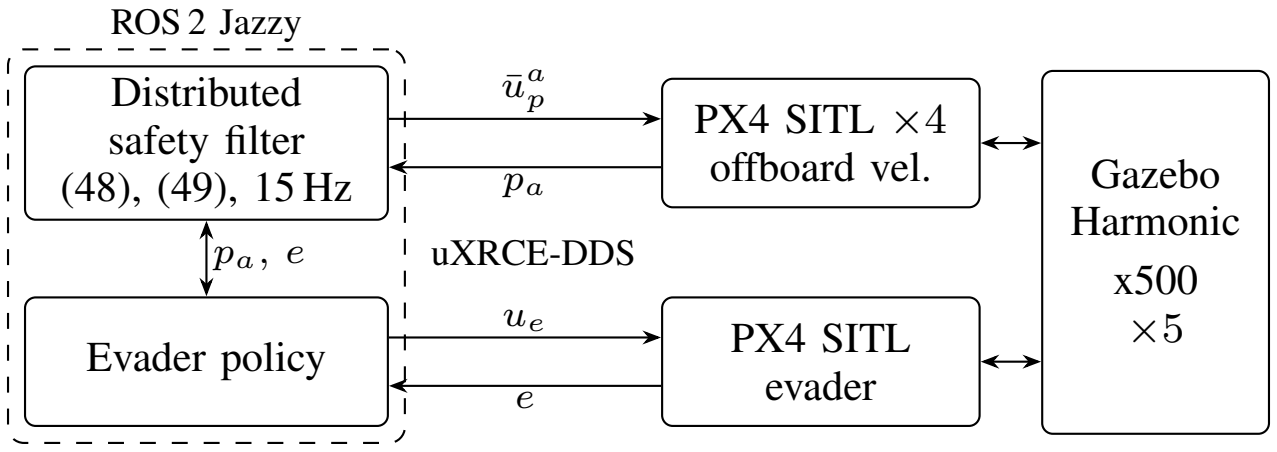
\begin{figure}[t]
  \centering
  \begin{tikzpicture}[font=\small,>={Stealth[length=2.4mm]}]
    \draw[->,thick] (-0.1,0) -- (4.2,0) node[below=1pt]{$x$};
    \draw[->,thick] (0,-0.1) -- (0,2.9) node[left=1pt]{$y$};
    \coordinate (p)  at (1.3,0.9);
    \coordinate (pt) at ($(p)+(35:0.75)$);
    \begin{scope}[shift={(p)},rotate=35]
      \draw[fill=blue!10,rounded corners=2pt] (-0.45,-0.42) rectangle (1.05,0.42);
      \fill (-0.2,0.42) rectangle (0.2,0.52);
      \fill (-0.2,-0.52) rectangle (0.2,-0.42);
      \node at (0.375,0.17) {$\ell$};
    \end{scope}
    \node[below right=-1pt] at (p) {$p_i$};
    \draw[dashed,gray] (p) -- ++(2.1,0);
    \draw ($(p)+(1.55,0)$) arc (0:35:1.55);
    \node at ($(p)+(17:1.8)$) {$\theta_i$};
    \draw[->,thick] (p) -- ($(p)+(35:2.1)$) node[right=1pt]{$v_i$};
    \fill (p) circle (1.5pt);
    \fill[red!80!black] (pt) circle (2pt);
    \node[red!80!black,below right=-1pt] at (pt) {$\tilde p_i$};
  \end{tikzpicture}
  \caption{Unicycle pursuer $i$ with position $p_i=[x_i,y_i]^\top$, heading
    $\theta_i$ and look-ahead point $\tilde p_i=[x_i+\ell\cos\theta_i,\ y_i+\ell\sin\theta_i]^\top$.}
  \label{fig:lookahead}
\end{figure}
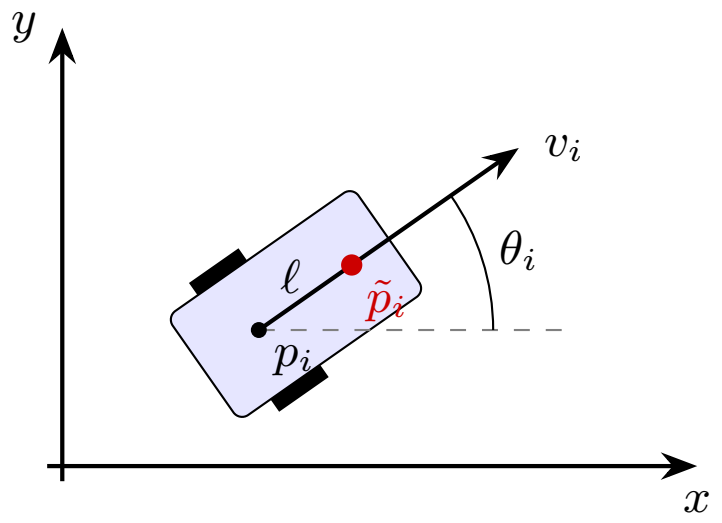
\begin{figure*}[t]
  \centering
  \ifdefined\gzh\else\newlength{\gzh}\fi
  \setlength{\gzh}{0.3900\textwidth}
  \ifdefined\gzboxa\else\newsavebox{\gzboxa}\fi
  \sbox{\gzboxa}{\includegraphics[height=\gzh]{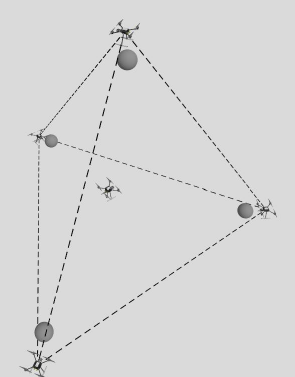}}
  \ifdefined\gzboxb\else\newsavebox{\gzboxb}\fi
  \sbox{\gzboxb}{\includegraphics[height=\gzh]{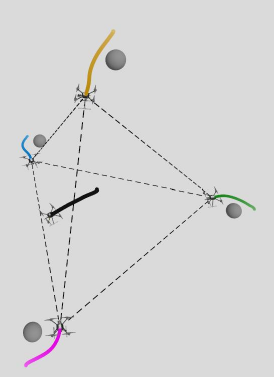}}
  \ifdefined\gzboxc\else\newsavebox{\gzboxc}\fi
  \sbox{\gzboxc}{\includegraphics[height=\gzh]{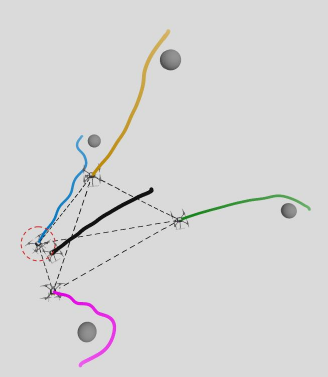}}
  \begin{subfigure}[b]{\wd\gzboxa}
    \usebox{\gzboxa}
    \caption{$t = 0.00$\,s}
    \label{fig:sitl_a}
  \end{subfigure}%
  \hspace{0.01\textwidth}%
  \begin{subfigure}[b]{\wd\gzboxb}
    \usebox{\gzboxb}
    \caption{$t = 4.33$\,s}
    \label{fig:sitl_b}
  \end{subfigure}%
  \hspace{0.01\textwidth}%
  \begin{subfigure}[b]{\wd\gzboxc}
    \usebox{\gzboxc}
    \caption{$t = 10 $\,s}
    \label{fig:sitl_c}
  \end{subfigure}%

  \vspace{2pt}
  \includegraphics{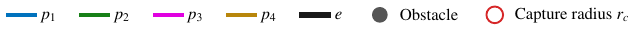}
  \caption{
    Gazebo/PX4 software-in-the-loop simulation of four quadrotor pursuers
    under the distributed CBF-based controller over $\mathcal{K}_4$, with
    four static obstacles, against the bisector edge policy. The dashed circle in (c) is the
    outline of the sphere of radius $r_c = 1.5$\,m around the capturing
    pursuer $p_1$. The evader is captured at
    $t = 10$\,s.}
  \label{fig:sitl_snapshots}
\end{figure*}
Fig. \ref{fig:snap3d} shows that, under all three policies, the pursuers
steer around the obstacles, keep the evader encircled, and capture it at
$t=4.18$\,s, $4.72$\,s and $5.12$\,s, respectively. Under BEP, the evader
comes very close to the edge $p_1p_2$ at about $2$\,s, after which the
volumes $V_{123}$ and $V_{142}$ of the two faces sharing this edge drop
together to the order of $10^{-2}$\,m$^3$ and remain close to zero,
whereas all signed volumes, and hence $V_{\mathcal H}$, remain positive
until capture (Fig. \ref{fig:vol_bep}). Under NP, the evader comes very
close to the face $\mathcal F_{123}$ at about $1.3$\,s, after which only
$V_{123}$ remains close to zero (Fig. \ref{fig:vol_np}). Similarly,
under RP, all signed volumes remain positive until capture
(Fig. \ref{fig:vol_rp}).
\begin{figure*}[t]
  \centering
  \ifdefined\cbfh\else\newlength{\cbfh}\fi
  \setlength{\cbfh}{0.215\textwidth}
  \ifdefined\cbfboxa\else\newsavebox{\cbfboxa}\fi
  \ifdefined\cbfboxb\else\newsavebox{\cbfboxb}\fi
  \ifdefined\cbfboxc\else\newsavebox{\cbfboxc}\fi
  \sbox{\cbfboxa}{\includegraphics[height=\cbfh]{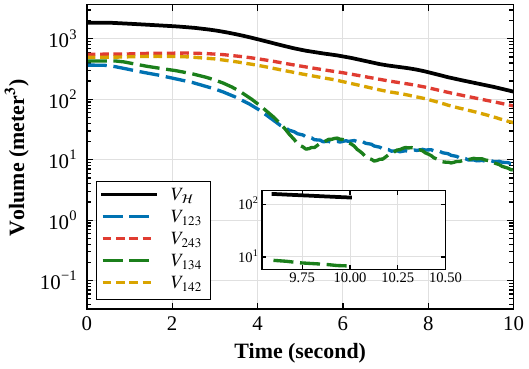}}
  \sbox{\cbfboxb}{\includegraphics[height=\cbfh]{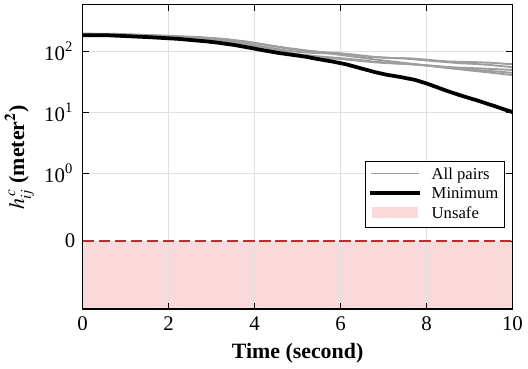}}
  \sbox{\cbfboxc}{\includegraphics[height=\cbfh]{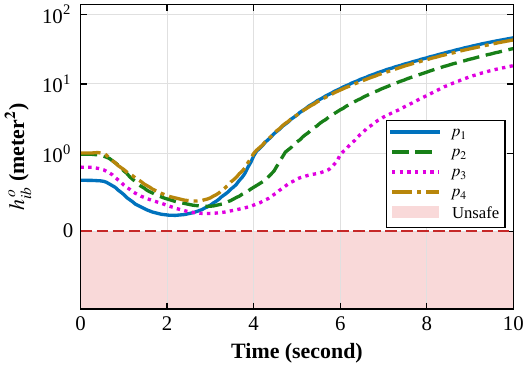}}
  \begin{subfigure}[b]{\wd\cbfboxa}
    \usebox{\cbfboxa}
    \caption{Signed volumes}
    \label{fig:sitl_volumes}
  \end{subfigure}\hfill
  \begin{subfigure}[b]{\wd\cbfboxb}
    \usebox{\cbfboxb}
    \caption{Inter-pursuer collision avoidance}
    \label{fig:sitl_collision}
  \end{subfigure}\hfill
  \begin{subfigure}[b]{\wd\cbfboxc}
    \usebox{\cbfboxc}
    \caption{Static obstacle avoidance}
    \label{fig:sitl_obstacles}
  \end{subfigure}
  \caption{CBFs along the Gazebo/PX4 SITL run of Fig.~\ref{fig:sitl_snapshots}.
    (a)~Signed volumes $V_{jkl}$ and $V_{\mathcal{H}}$, which remain positive until
    capture at $t = 10$\,s, i.e., the evader remains encircled.
    (b)~Collision avoidance CBFs $h^{c}_{ij}$ in \eqref{eq:h_col} for all pairs of pursuers and
    their minimum.
    (c)~Obstacle avoidance CBF $h^{o}_{ib}$ in \eqref{eq:h_obs} of each pursuer $p_i$ with respect
    to its closest obstacle. The shaded regions $h^{c}_{ij} < 0$ and $h^{o}_{ib} < 0$
    are unsafe.}
  \label{fig:sitl_cbfs}
\end{figure*}
We perform $100$ Monte Carlo trials under BEP, without obstacles and
collision avoidance constraints, with the pursuers' initial positions fixed
as above and the evader's initial position drawn at random inside
$\mathcal{H}(0)$. As in Section \ref{sec:res2d}, although the bound
$\bar t_c$ in \eqref{eq:capture_bound_3d} for pure pursuit is not
guaranteed to hold under the proposed filter, we verify numerically in
Fig. \ref{fig:mc_bep} whether it is satisfied over random trials. We find
that all the constraints remain jointly feasible in every trial until
capture, and Fig. \ref{fig:mc_bep} shows that
$t_{\rm sim}\le0.6\,\bar t_c$ in $95$ trials, whereas $t_{\rm sim}$
slightly exceeds $\bar t_c$ in the other $5$.

Fig. \ref{fig:cen_vs_dist} compares the distributed and centralized
safety filters under BEP over the communication graph structures $\mathcal{G}=\mathcal{K}_4$ and $\mathcal{G}=\mathcal{C}_4$ as shown in Fig. \ref{fig:graphs}, with the
encirclement and obstacle avoidance constraints, through
\begin{equation*}
\begin{aligned}
  \delta_p(t)&:=\max_{a\in[4]}\|p_a^{\rm dis}(t)-p_a^{\rm cen}(t)\|,\\
  \delta_u(t)&:=\max_{a\in[4]}\|\bar u_p^a(t)-u_p^{a,\star}(t)\|,\\
  \delta_f(t)&:=\max_{a\in[4]}\|\bar u_p^a(t)-u_{\rm nom}^a(t)\|,
\end{aligned}
\end{equation*}
where $p_a^{\rm dis}$ and $p_a^{\rm cen}$ denote the positions of pursuer
$a$ under the distributed and centralized safety filters, respectively,
from the same initial condition, and, with a slight abuse of notation,
$\bar u_p^a(t)$, $u_p^{a,\star}(t)$ and $u_{\rm nom}^a(t)$ denote the
distributed input from \eqref{eq:loc_opt}, the centralized solution of
\eqref{eq:gen_opt} and the nominal input \eqref{eq:pure_pursuit} respectively, all
evaluated along the distributed closed loop \eqref{eq:spd}. 
Until the encirclement and obstacle avoidance constraints become active at about
$2$\,s, the filter does not intervene, i.e., $\delta_f=0$, and the input
gap $\delta_u$ and the position gap $\delta_p$ both remain below
$10^{-4}$. Once these constraints become active (shaded regions in
Fig. \ref{fig:cen_vs_dist}), the filter intervention $\delta_f$ reaches
$0.8$--$1.3$\,m/s (Fig. \ref{fig:cd_filter}), whereas, apart from a brief
transient at activation, $\delta_u$ stays
about two orders of magnitude smaller (Fig. \ref{fig:cd_input}) and
$\delta_p$ remains on the order of $10^{-2}$\,m
(Fig. \ref{fig:cd_pos}). Hence, the distributed safety filter closely
recovers the centralized one, over both graphs.
\subsubsection{Validation with Practical Robot Simulations}
To assess the controller beyond the single-integrator model, we validate
it in a software-in-the-loop (SITL) simulation in which every agent is a
simulated x500 quadrotor flown by the PX4 autopilot~\cite{meier2015px4} in
Gazebo Harmonic~\cite{koenig2004gazebo}. As shown in
Fig. \ref{fig:sitl_arch}, each of the five vehicles runs its own PX4
SITL instance, which communicates with ROS\,2
Jazzy~\cite{macenski2022ros2} through uXRCE-DDS. The four pursuers run
the distributed controller given by \eqref{eq:loc_opt} and \eqref{eq:spd}
at $15$\,Hz, each using only the states, mismatch variables and
multipliers of its neighbors. The controller is designed for the SI model
\eqref{eq:si}, and the resulting inputs $\bar u^{a}_{p}$ are sent to PX4 as
velocity setpoints in offboard mode, using the positions reported by PX4;
the evader, under BEP, is commanded in the same way. The velocities applied
in the loop are thus those achieved by the PX4 flight controller in
tracking these setpoints.

Fig. \ref{fig:sitl_snapshots} shows that the pursuers steer around the
obstacles, keep the evader encircled, and capture it at $t=10$\,s. As
under BEP in Section \ref{sec:numerics_3D_SI}, the volumes $V_{123}$ and
$V_{134}$ of the two faces sharing the edge $p_1p_3$ decrease together,
whereas all signed volumes, and hence $V_{\mathcal H}$, remain positive
until capture (Fig. \ref{fig:sitl_volumes}). In contrast to Figs. \ref{fig:snap3d_bep} and \ref{fig:vol_bep}, the
volumes do not fall very close to zero, and capture takes longer, reflecting the larger scale and the quadrotor dynamics of the SITL setup.
Furthermore, the minimum of the collision avoidance CBFs $h^c_{ij}$
decreases as the pursuers close in on the evader but remains positive
(Fig. \ref{fig:sitl_collision}), and all obstacle avoidance CBFs
$h^o_{ib}$ remain positive (Fig. \ref{fig:sitl_obstacles}), i.e., the
pursuers avoid collisions with each other and with the obstacles.
\subsection{Unicycle Pursuers in 2D}\label{sec:resuni}
Here, we consider $n=3$ unicycle pursuers and an evader whose dynamics
evolve as \eqref{eq:si_e} in $\mathbb{R}^2$. Pursuer $i$ has the state
$[x_i,y_i,\theta_i]^\top$, where $\theta_i$ is its heading, and evolves as
\begin{equation}\label{eq:unicycle}
  \dot x_i=v_i\cos\theta_i,\quad \dot y_i=v_i\sin\theta_i,\quad
  \dot\theta_i=\omega_i,
\end{equation}
with input $u_p^i=[v_i,\omega_i]^\top\in\mathcal U_i:=[-v_{\max},v_{\max}]
\times[-\omega_{\max},\omega_{\max}]$.  
Since $A_{jk}$ in \eqref{eq:area_coord} depends only on the positions $p_i=[x_i,y_i]^\top$, \eqref{eq:lie_area} and \eqref{eq:unicycle} give, e.g., $L_{\tilde g_j}h_{jk}=\big[(c^j_{jk})^\top\operatorname{col}(\cos\theta_j,\sin\theta_j),\ 0\big]$. Hence, the turn rates $\omega_i$ do not appear in $\dot A_{jk}$, and the coefficient of $v_j$ vanishes whenever the heading of pursuer $j$ is orthogonal to $c^j_{jk}$
(Remark~\ref{rem:reldeg2d}).
We therefore consider, instead of the actual position $p_i$, the look-ahead position \cite{mestres2024distributed} $\tilde p_i$ given by
\begin{equation}\label{eq:lookahead}
  \tilde p_i=\begin{bmatrix}\tilde x_i\\ \tilde y_i\end{bmatrix}
  :=\begin{bmatrix}x_i+\ell\cos\theta_i\\ y_i+\ell\sin\theta_i\end{bmatrix},
  \, \, \ell>0,
\end{equation}
which is depicted in Fig. \ref{fig:lookahead}. 
Differentiating \eqref{eq:lookahead} along \eqref{eq:unicycle} gives
\begin{equation}\label{eq:M}
  \dot{\tilde p}_i=M(\theta_i)\,u_p^i,\, \text{where} \, \,
  M(\theta_i):=\begin{bmatrix}\cos\theta_i & -\ell\sin\theta_i\\
  \sin\theta_i & \ell\cos\theta_i\end{bmatrix},
\end{equation}
which, together with $\dot\theta_i=\omega_i$, gives control-affine dynamics
for the state $z_p^i:=[\tilde x_i,\tilde y_i,\theta_i]^\top$. Unlike for
the positions $p_i$, the turn rate $\omega_i$ now appears in
$\dot{\tilde p}_i$, and hence in $\dot{\tilde A}_{jk}$, where
$\tilde A_{jk}:=\det[\,\tilde p_j-e,\ \tilde p_k-e\,]$ is the signed area
formed with the look-ahead points.
\begin{figure*}[t!]
   \centering
   \snap{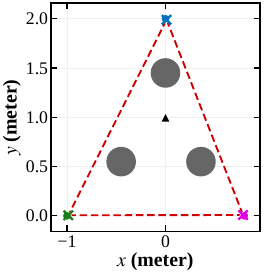}{0.00}\hfill
   \snap{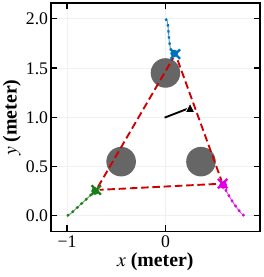}{3.82}\hfill
   \snap{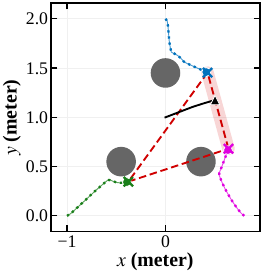}{7.62}\hfill
   \snap{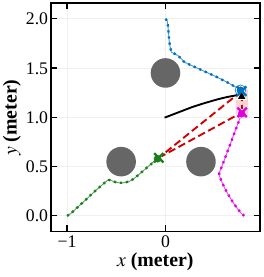}{11.56}

   \vspace{2pt}
   \unisnaplegend
   \caption{Snapshots of three unicycle pursuers in 2D under the distributed
   CBF-based controller, with three static obstacles, against the closest link policy of the evader. The encirclement triangle is formed by the look-ahead points $\tilde{p}_i$. The evader remains encircled and is captured at $t=11.56$\,s.}
   \label{fig:snap_uni}
\end{figure*}
We therefore apply Sections \ref{sec:problem}--\ref{sec:distributed} with
$\tilde p_i$ in place of $p_i$, i.e., we enforce
$e\in\mathcal H(\tilde p_1,\tilde p_2,\tilde p_3)$, which keeps the evader
within distance $\ell$ of $\mathcal H(p_1,p_2,p_3)$, and impose
Definitions \ref{def:col} and \ref{def:obs} on $\tilde p_i$ with $D+2\ell$
and $D_b+\ell$, which imply them for $p_i$. Capture
(Definition \ref{def:capture}) is still defined on $p_i$, and we take
$\ell<r_c$, so that the evader cannot reach a vertex of
$\mathcal H(\tilde p_1,\tilde p_2,\tilde p_3)$ before capture.

With $c^j_{jk}$, $c^k_{jk}$ and $c^e_{jk}$ from \eqref{eq:grad_area}
evaluated at $\tilde p_j$, $\tilde p_k$ and $e$, and
$\eta_{jk}=-\mu_m\|\tilde p_j-\tilde p_k\|$, the encirclement constraint
\eqref{eq:cbf2d} reads
\begin{equation*}\label{eq:cbf_uni}
  (c^j_{jk})^\top M(\theta_j)\,u_p^j+(c^k_{jk})^\top M(\theta_k)\,u_p^k
  \ \ge\ \mu_m\|\tilde p_j-\tilde p_k\|-\beta\tilde A_{jk},
\end{equation*}
for all $(j,k)\in\mathcal P$, in which both inputs appear. Along similar lines, the collision and obstacle avoidance constraints can be obtained from \eqref{eq:cbf_col} and \eqref{eq:cbf_obs}, respectively,
with $\tilde p_i$ in place of $p_i$; it can be verified that both have relative degree one.

\textit{Necessary condition for joint feasibility of encirclement constraints:} Since $M(\theta_i)$ in \eqref{eq:M} is the
rotation of the matrix $\mathrm{diag}(1,\ell)$ by $\theta_i$, the velocity set with respect to look-ahead position $\tilde p_i$ given by 
$M(\theta_i)\,\mathcal U_i$ from \eqref{eq:M} is a rectangle centered at the
origin, with half-widths $v_{\max}$ along the heading and
$\ell\omega_{\max}$ across it, which does not depend on $\tilde p_i$, and
thus Assumption~\ref{ass:posind} is satisfied. This rectangle contains the
evader's velocity set, the disc of radius $\mu_m$, if and only if
$\mu_m\le\min\{v_{\max},\ell\omega_{\max}\}$. By Theorem \ref{thm:nec}, this is a necessary condition for joint feasibility of the encirclement constraints.
\begin{figure*}[thbp!]
   \centering
   \begin{subfigure}{0.32\textwidth}
      \centering
      \includegraphics[width=\textwidth]{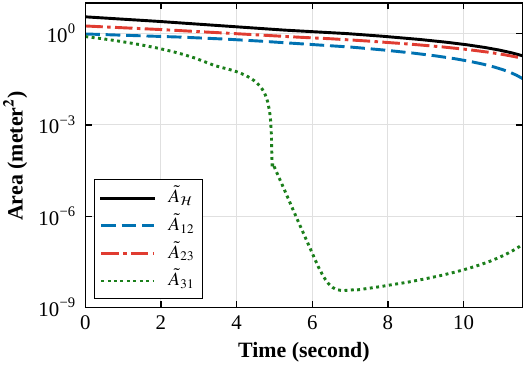}
      \caption{Signed areas (log scale)}
      \label{fig:uni_clp_areas}
   \end{subfigure}\hfill
   \begin{subfigure}{0.32\textwidth}
      \centering
      \includegraphics[width=\textwidth]{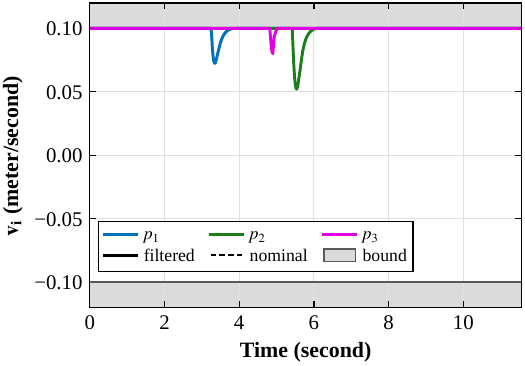}
      \caption{Speeds}
      \label{fig:uni_clp_speeds}
   \end{subfigure}\hfill
   \begin{subfigure}{0.32\textwidth}
      \centering
      \includegraphics[width=\textwidth]{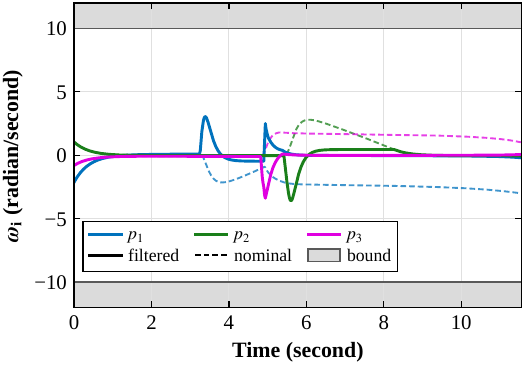}
      \caption{Turn rates}
      \label{fig:uni_clp_turn}
   \end{subfigure}
   \caption{Unicycle pursuers in 2D over $\mathcal{K}_3$ against the closest link policy. (a) Signed areas $\tilde A_{jk}$ and $\tilde A_{\mathcal H}$ of the look-ahead triangle, which remain positive, i.e., the evader remains encircled. (b)--(c) Filtered inputs (solid) and nominal inputs \eqref{eq:nom_uni} (dashed), evaluated along the filtered trajectory; the shaded regions lie outside the input bounds. In (b), the nominal speed equals $v_{\max}$.}
   \label{fig:uni_clp_inputs}
\end{figure*}
\begin{figure}[thbp!]
   \centering
   \includegraphics[width=0.85\linewidth]{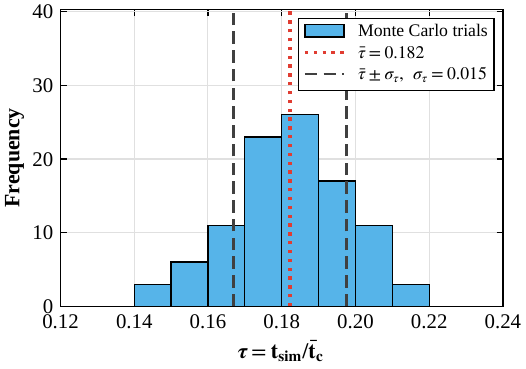}
   \caption{Ratio $t_{\mathrm{sim}}/\bar{t}_c$ for unicycle pursuers over 100 Monte Carlo trials against the closest link policy without obstacles and collision avoidance constraints, where $t_{\rm sim}$ is the capture time under the proposed filter and $\bar{t}_c$ is the capture-time bound \eqref{eq:capture_bound_uni} of the nominal controller \eqref{eq:nom_uni}. Although this bound need not hold under the safety filter, every trial ends in capture within $0.22\,\bar{t}_c$.}
   \label{fig:uni_montecarlo}
\end{figure}
\subsubsection{Nominal Controller}
As the nominal controller, each pursuer applies the turn-rate law
adapted from \cite{ref_patra2026finite} at full speed $v_{\max}$,
\begin{equation}\label{eq:nom_uni}
  u_{\rm nom}^i=\Big[\,v_{\max},\  \frac{v_{\max}\sin\sigma_i}{\rho_i}
  +k\,\sigma_i\Big]^\top,
\end{equation}
where $\rho_i:=\|e-p_i\|$ and
$\sigma_i:=\operatorname{atan2}\big(\sin(\chi_i-\theta_i),\,
\cos(\chi_i-\theta_i)\big)\in(-\pi,\pi]$, with $\chi_i:=\operatorname{atan2}(y_e-y_i,\,x_e-x_i)$ being the line-of-sight angle from $p_i$ to $e$.  
Following \cite{ref_patra2026finite}, the gain is chosen as $k\in(k_{\min},k_{\max}]$, where
$k_{\min}:=\frac{\mu_m}{r_c}\sqrt{\frac{v_{\max}}{2(v_{\max}-\mu_m)}}$ and
$k_{\max}:=(\omega_{\max}-v_{\max}/r_c)/\pi$. 
When this controller is used in isolation, without the safety filter, the evader is captured within \cite[Theorem $1$]{ref_patra2026finite}
\begin{equation}\label{eq:capture_bound_uni}
  t_c\le\bar t_c:=\min_{i\in[3]}\frac{\rho_i(0)-r_c+\Gamma_i}{\Delta(k)},
\end{equation}
where $\Delta(k):=(v_{\max}-\mu_m)-\frac{v_{\max}\mu_m^2}{2k^2r_c^2}>0$ and
$\Gamma_i:=\frac{v_{\max}}{k}\big(\frac{\mu_m|\sigma_i(0)|}{2kr_c}
+\frac{\sigma_i^2(0)}{4}\big)$.
\subsubsection{Numerical Simulations}
We consider $v_{\max}=0.1$\,m/s, $\mu_m=0.07$\,m/s,
$\omega_{\max}=10$\,rad/s, $\ell=0.015$\,m and $k=k_{\max}=2.55$, with the
initial positions of Section~\ref{sec:res2d} and the initial headings
$\theta(0)=(-0.77,0.39,2.55)$\,rad. We present results for CLP, one of the evader policies considered in Section \ref{sec:numerics_2D_SI}.

Fig. \ref{fig:snap_uni} shows that the pursuers steer around the
obstacles and keep the evader encircled by the look-ahead triangle until
capture at $t=11.56$\,s. Once the evader comes very close to the edge
$\tilde p_3\tilde p_1$, $\tilde A_{31}$ remains close to zero, whereas all
signed areas remain positive (Fig. \ref{fig:uni_clp_areas}). The filter
only briefly lowers the speeds below $v_{\max}$
(Fig. \ref{fig:uni_clp_speeds}), and, once the evader is very close to
this edge, it keeps the turn rates close to zero instead of the nominal
ones, so that the pursuers move nearly straight while closing in
(Fig. \ref{fig:uni_clp_turn}).
We perform $100$ Monte Carlo trials under CLP, without obstacles and
collision avoidance constraints, with the pursuers' initial positions and
headings fixed as above and the evader's initial position drawn at random
inside $\mathcal H(\tilde p_1(0),\tilde p_2(0),\tilde p_3(0))$. As before,
although the bound $\bar t_c$ in \eqref{eq:capture_bound_uni} is not
guaranteed to hold under the filter, we find that all the constraints
remain jointly feasible in every trial until capture, and
Fig. \ref{fig:uni_montecarlo} shows that capture occurs within
$0.22\,\bar t_c$.
\section{Conclusion}
In this work, we formalized signed-area certificates of encirclement in 2D, signed-volume certificates in 3D, and encoded both as robust CBF constraints for pursuers with general control-affine dynamics. These constraints are affine in the pursuers' inputs and account for the worst-case evader input. We enforced them jointly with input, collision, and obstacle avoidance constraints through a distributed safety filter. We then presented case studies with single-integrator pursuers in 2D and 3D and unicycle pursuers in 2D. Furthermore, we showed that the encirclement constraints cannot be satisfied at every encircled state if the evader can attain an instantaneous velocity that some pursuer cannot. 

A general necessary and sufficient condition for the joint feasibility of
all constraints, particularly the encirclement constraints, remains an
interesting direction for future work. The proposed framework assumes that the evader is initially encircled. Extending the CBF constraints to drive initially negative certificates to zero in finite time, and hence to achieve encirclement when the evader initially lies outside the pursuers' convex hull, is another direction for future work. Further directions include conditions under which the filter preserves the capture properties of the nominal controller, and experiments with physical robots.
\section*{Acknowledgement}
The authors thank Prof. Shaunak D. Bopardikar and Dr. Prajakta Surve for helpful discussions.
\bibliographystyle{IEEEtran}
\bibliography{bibiliography}
\end{document}